\documentclass[aps,prb,twocolumn,floatfix]{revtex4-2}

\usepackage{psfrag,epsfig,amsfonts,amssymb,amsmath,wasysym,bm}
\usepackage{bbold}
\usepackage{color}

\usepackage[inline]{enumitem} % enumerated lists

\newcommand{\e}{\mathrm{e}}		% Euler number
\newcommand{\RR}{{\mathbb R}}
\newcommand{\CC}{{\mathbb C}}

\newcommand{\tr}{\operatorname{tr}}
\newcommand{\hr}{{\cal H}}
\newcommand{\ord}{{\cal O}}

\newcommand{\lmat}{\left( \begin{matrix}}	% matrix begin
\newcommand{\rmat}{\end{matrix} \right)}	% matrix end
\providecommand{\opnorm}[1]{\|#1\|_{\!\!\; op}}

\newcommand{\LD}[1]{\textcolor{black}{#1}}

\newcommand{\hh}{G}

\newcommand{\xx}{b}

\begin{document}

\title{Constrained rethermalization: analytical results for the XX-model}
%\title{Generalized rethermalization: analytical results for the XX-model}

\author{Leon Stegelmann}
\author{Peter Reimann}
\affiliation{Faculty of Physics, 
Bielefeld University, 
33615 Bielefeld, Germany}
\date{\today}

\begin{abstract}
We consider the XX-spin-chain model, constrained 
to  a preset eigenspace 
of a conserved quantity,
namely the total spin in $z$-direction.
Within this subspace, 
we explore a quantum quench scenario, where
the system's initial state is given by  
the canonical Gibbs ensemble 
of a slightly perturbed spin-chain.
Focusing 
on local
perturbations and observables,
we analytically show that the system rethermalizes 
for sufficiently large times and system sizes.
\end{abstract}

\maketitle

%%%%%%%%%%%%%%%%%%%%%%%%%%%%%%%%%%%%%%%%%%%%%%%%%%%%%%%
\section{Introduction}
\label{s1}

Statistical mechanics for systems in thermal equilibrium
is one of the most successful theories in physics.
In particular, it is understood that the theory is applicable to 
essentially any many-body system 
after evolving for a sufficiently long time 
without time-dependent external perturbations.
A satisfying explanation of why this is true is 
however still widely considered as not yet available.
More precisely speaking,
this so-called problem of 
thermalization may be formulated as follows:
The system is described by some given 
(time-independent) 
many-body Hamiltonian
and some given, generally out-of-equilibrium initial 
condition.
The challenge is to show that after sufficiently long times 
all observable (experimentally realistic)
system properties agree very well 
with the pertinent expectation values as predicted 
by equilibrium statistical mechanics.
In doing so, 
and tacitly focusing on quantum systems,
the salient point is that only the basic laws 
of quantum mechanics 
may be used, but not any additional 
unproven hypothesis or uncontrolled approximation.
Moreover, a statement about some specific, given system 
is required, as opposed to, for instance, a statement that applies with
high probability when considering some random  
ensemble of 
Hamiltonians or initial conditions.

Rigorous analytical results along these lines are 
still relatively scarce, see for instance 
Refs.~\cite{tas24a,tas24b,tas24c,roo24,rei25}
and the discussions therein.
In our present study, we carry on the explorations
of the specific previous work \cite{rei25},
considering the common XX-spin-chain model 
after a weak local quantum quench:
Choosing as initial condition the canonical 
ensemble (Gibbs state) of a locally perturbed system, 
re-thermalization was demonstrated in Ref.~\cite{rei25}
in the sense that local observables (and sums thereof) 
approach the canonical expectation values pertaining to 
the unperturbed (post-quench) Hamiltonian 
for the vast majority of all sufficiently late times,
i.e., after initial relaxation processes have died out, 
and apart from the extremely rare but unavoidable 
quantum recurrences (for more details we refer 
to Secs.~\ref{s3} and \ref{s6}).
In our present work, the main goal is to significantly 
extend the class of admitted initial conditions
by constraining the above-mentioned canonical
Gibbs ensembles to an arbitrary but fixed subspace
of the total spin in $z$-direction, which amounts to
a conserved quantity in our present setup.
Physically, such a situation arises quite naturally,
for instance, after a quantum mechanical 
measurement of the system's total spin.
Further mathematical and physical details will be 
provided in the next section.

%%%%%%%%%%%%%%%%%%%%%%%%%%%%%%%%%%%%%%%%%%%%%%%%%%%%%%%
\section{Outline and motivation}
\label{s2}

We consider the XX-spin-chain Hamiltonian 
\begin{eqnarray}
H = 
- J \sum_{l=1}^{L-1}  \, (s^x_{l+1}s^x_l  + s^y_{l+1}s^y_l)
- \hh \sum_{l=1}^{L} \, s_l^z
\, ,
\label{1}
\end{eqnarray}
with open boundary conditions, 
chain length $L$,
nearest neighbor interaction $J$,
and external field $\hh$.
Furthermore,
$s^{x,y,z}_l$ are spin-1/2 operators 
at the chain sites $l$.
This Hamiltonian is a well-known, so-called
noninteracting integrable model which can be
diagonalized by means of a Jordan-Wigner 
transformation,
and exhibits an extensive 
number of conserved quantities
%, as detailed 
(see for instance 
%in 
Refs.~\cite{cru81,sto92,sto95,der00,bar70,bar71,lie61,rei25} 
and further references therein). 
A particularly important 
%example 
conserved quantity
is the
total spin in $z$-direction,
\begin{eqnarray}
S_z:=\sum_{l=1}^L s_l^z
\ .
\label{2}
\end{eqnarray}

Given some initial condition $\rho(0)$, 
and working in units with $\hbar=1$,
the system's state at time $t>0$ 
can thus be written as
\begin{eqnarray}
\rho(t) = e^{-iHt}\rho(0)\,e^{iHt}
\ ,
\label{3}
\end{eqnarray}
and the concomitant expectation value of
an observable $A$ (Hermitian operator) as
\begin{eqnarray}
\langle A\rangle_t:=\tr\{\rho(t) A\}
\ .
\label{4}
\end{eqnarray}

In our previous work \cite{rei25}, we specifically focused
on initial states of the form
\begin{eqnarray}
\rho(0) & := & e^{-\beta H_{\! g}}/\tr\{e^{-\beta H_{\! g}}\}
\, ,
\label{5}
\end{eqnarray}
with inverse thermal energy $\beta$ and 
a perturbed Hamiltonian $H_g$ of the form
\begin{eqnarray}
H_{\! g}:=H - g V
\ ,
\label{6}
\end{eqnarray}
where $V$ is a local perturbation.
While $\rho(0)$ in Eq.~(\ref{5}) thus amounts to a 
thermal equilibrium state (canonical 
%or 
Gibbs ensemble) with respect to
the modified Hamiltonian $H_{\! g}$, it is generally 
a non-equilibrium initial state with respect to 
the Hamiltonian $H$ which governs the dynamics (\ref{3})
of the actual system under consideration.
Focusing on single-site perturbations and observables 
of the form $V=s_\nu^a$ and $A=s_\mu^b$
with $\nu, \mu \in\{1,...,L\}$ and $a,b\in\{x,y,z\}$,
we were able to analytically show that the systems exhibits
rethermalization in the sense that the expectation values
(\ref{4}) are after sufficiently long times $t$
practically indistinguishable from the corresponding
thermal equilibrium values
\begin{eqnarray}
\langle A\rangle_{\rm th} := \tr\{\rho_{\rm can} A\}
\ ,
\label{7}
\end{eqnarray}
where $\rho_{\rm can}$ is the 
%canonical (or Gibbs) 
canonical Gibbs
ensemble of the pertinent system 
Hamiltonian (\ref{1}),
\begin{eqnarray}
\rho_{\rm can}:=Z^{-1} e^{-\beta H}\ ,\ \ Z:=\tr\{e^{-\beta H}\}
\ .
\label{8}
\end{eqnarray}
A more detailed account of these results and their
derivation will be provided in Sec. \ref{s3}.

The main objective of our present work is to extend
%those previous 
those
results from Ref. \cite{rei25} to
%the case that the original 
%therein considered
cases where the
initial condition from Eq.~(\ref{5}) is 
%furthermore
additionally
constrained to an eigenspace of the conserved 
quantity $S_z$ from Eq.~(\ref{2}).
For a more precise formulation of this idea,
%Formally, 
it is convenient to 
%rewrite 
denote
the eigenvalues $\{-L/2,...,L/2\}$
of $S_z$
% in (\ref{2}) in the form 
as $a-L/2$ with 
$a\in\{0,1,...,L\}$,
the corresponding eigenspaces as $\hr_a$, 
and the projectors onto these eigenspaces
as $P_a$,
implying
\begin{eqnarray}
S_z = \sum_{a=0}^L (a-L/2)\, P_a
\ .
\label{9}
\end{eqnarray}
%Accordingly, we now 
The idea is now to choose instead of the 
%ensemble 
initial state
from Eq.~(\ref{5})
its projection or restriction onto one of those 
eigenspaces $\hr_a$,
\begin{eqnarray}
\rho(0) & := & P_a e^{-\beta H_{\! g}} P_a /\tr\{P_a e^{-\beta H_{\! g}} P_a \}
\, .
\label{10}
\end{eqnarray}
Likewise, the pertinent thermal equilibrium ensemble from Eq.~(\ref{8})
then assumes the modified (or ``constrained'')
form
\begin{eqnarray}
\rho_{\rm can}:=Z^{-1} P_a e^{-\beta H} P_a\ ,\ \ Z:=\tr\{P_a e^{-\beta H} P_a \}
\ .
\label{11}
\end{eqnarray}

In passing we note that one of the two factors $P_a$ is redundant in the
traces in (\ref{10}) and (\ref{11}) due to their cyclic invariance and 
the property $P_a^2=P_a$.
Likewise, one of the $P_a$'s is redundant in the first definition 
in (\ref{11}) since $[H,S_z]=0$ and thus $[H,P_a]=0$.
On the other hand, we generally do {\em not} require that $[V,S_z]=0$,
hence $P_a$ generally does not commute with 
$H_{\! g}$ in (\ref{6}) and with $\rho(0)$ in (\ref{5}),
and analogously for the right-hand side of Eq. (\ref{10}).
For similar reasons one finds that Eqs.~(\ref{3}), (\ref{10}),
and (\ref{11}) are independent of the choice of $G$ 
in Eq.~(\ref{1}).
%, see also at the end of Appendix \ref{appA}. 
In other words, 
%in the above constrained setup, 
the quantity $G$ can still be chosen arbitrarily.

The physical meaning of the modified initial state 
in (\ref{10}) can be understood, for instance, as follows.
Initially (for times $t<0$), the system is governed by the Hamiltonian 
$H_{\! g}$ and is in the concomitant ``bare'' canonical equilibrium 
state from (\ref{5}).
At time $t=0$, the pertinent system Hamiltonian suddenly 
changes from $H_{\! g}$ to $H$ (quantum quench).
%Moreover, 
In addition,
a measurement of the spin from Eq.~(\ref{2}) is performed,
resulting in a projection onto one of its eigenspaces
and thus in a system state of the form (\ref{10}).
Altogether, the initial state may thus be viewed as arising via
a combined quantum quench and measurement scenario.

Incidentally, since $P_a$ commutes with $H$ and thus with 
the propagator $e^{-iHt}$ in Eq.~ (\ref{5}), the above-mentioned measurement 
of the spin may equally well be performed at any time point between zero 
and the time at which the measurement of $A$ in Eq.~(\ref{4}) takes place.

%Likewise, 
In the same vein, Eq. (\ref{11}) may be viewed as a modified 
thermal (canonical) 
ensemble, where a conserved quantity is forced
(via a projective measurement)
%during the system preparation)  
to fulfill some extra constraint.
Roughly speaking, the situation is thus somewhat similar 
as for the so-called generalized Gibbs ensembles (GGE).
The main difference is that in the case of the GGE it are the expectation
values rather than the eigenvalues 
%of the conserved quantity 
which are required to assume some preset values.

We finally note 
that 
%the case 
$\beta=0$ implies the trivial behavior
$\rho(t)=\rho(0)$ according to Eqs.~(\ref{3}) and (\ref{5}) or (\ref{10}),
and is henceforth excluded. 
Likewise, 
%the case 
$\beta\to\pm\infty$
will be implicitly excluded 
by our approach, as detailed in the subsequent sections.

%%%%%%%%%%%%%%%%%%%%%%%%%%%%%%%%%%%%%%%%%%%%%%%%%%%%%%%
\section{Summary of previous results}
\label{s3}

This section summarizes the previously obtained results from Ref. \cite{rei25} 
concerning the problem of rethermalization for initial states of the 
form (\ref{5}).

The first step consists in
recalling the generalization of Onsager's regression 
hypothesis from Ref.~\cite{rei24}, establishing a
connection 
%between 
of the time-dependent expectation values 
(\ref{4}) with the temporal correlations in thermal equilibrium 
along the following lines.
Exploiting Eq.~(\ref{3}), the expectation values in Eq.~(\ref{4}) 
can be rewritten in the Heisenberg picture as
\begin{eqnarray}
\langle A\rangle_t & = & \tr\{\rho(0) A(t)\} 
\, ,
\label{12}
\end{eqnarray}
where
\begin{eqnarray}
A(t)
& := &
e^{iH t} A e^{-iHt}
\ .
\label{13}
\end{eqnarray}
%Similarly, 
Furthermore, the temporal correlations
(also called, among others, dynamic or 
two-point correlation functions) 
of $V$ and $A$
are defined as usual as
\begin{eqnarray}
C_{\! V\!\!A}(t)
& := & 
%\tr\{\rho_{can} V(t) A \} 
\langle V\! A (t)\rangle_{\!\rm th}
-
\langle V\rangle_{\!\rm th}
\langle A\rangle_{\!\rm th}
\ .
\label{14}
\end{eqnarray}
Focusing on initial states of the form (\ref{5}), and on
local perturbations $V$ 
%in (\ref{6}), and local 
and observables $A$, 
the generalization of Onsager's regression hypothesis
from Ref.~\cite{rei24} 
then consists in the approximation
\begin{eqnarray}
 \langle A\rangle_t - \langle A\rangle _{\!\rm th}
 & = &  
g \beta  \, \tilde C_{V\!A}(t)
\ ,
\label{15}
\\
\tilde C_{V\!A}(t)
& := &
\sum_{k=0}^\infty  \frac{(i \beta)^k}{(k+1)!}\,  
\frac{d^k}{dt^k} C_{V\!A}(t)
%C^{(k)}_{V\!A}(t)
\ .
\label{16}
\end{eqnarray}
Most importantly, the modulus of the neglected corrections
could be analytically bounded in Ref. \cite{rei25}
by $g^2\beta^2 \opnorm{V}^2 \opnorm{A} q(\beta)$,
where  $\opnorm{V}$ is the operator norm 
(largest eigenvalue in modulus) 
of $V$,
and the function
$q(\beta)$ is of order unity in many cases  \cite{rei24},
for instance if $J$, $G$, and $g$ in Eqs.~(\ref{1}) and (\ref{6})
are (at most) of the order of magnitude of the thermal 
energy $1/\beta$ in (\ref{5}).
Roughly speaking, and
working in units where $\opnorm{V}$, $\opnorm{A}$,
$J$, $G$, and $g$ are of order unity (or smaller),
Eq. (\ref{15}) thus amounts to a good approximation
at least for small-to-moderate $\beta$ 
and sufficiently small $g\beta$.

%%%%%%%%%%%%%%%%%%%%%%%%%%%%%%%%%%%%%%%%%%%%%%%%%%%%%%%
%\subsection{Step 2}
%\label{s32}

Taking for granted Eq. (\ref{15}),
the next step consist in the evaluation of the 
right-hand side of Eqs. (\ref{14}) and (\ref{16}).
In view of Eqs. (\ref{7}), (\ref{8}), and (\ref{13}),
analytically well-controlled results
along these lines are practically only feasible
by determining the eigenvalues and eigenvectors 
of the Hamiltonian $H$.
For our particular example from Eq. (\ref{1}),
this task can be readily accomplished by 
means of a Jordan-Wigner transformation,
as detailed for instance in 
Refs.~\cite{cru81,sto92,sto95,der00,bar70,bar71,lie61,rei25} 
%see non-thermalization
and further references therein. 
In this way one finds that
%denoting by 
%$\vec \xx :=(\xx_1,...,\xx_L)$ a vector 
%with $L$ ``binary'' components $\xx_k\in\{0,1\}$, 
the 
%so obtained 
$2^L$ eigenvalues and eigenvectors
of $H$ can be written in the form
\begin{eqnarray}
E(\vec \xx) 
& := & \frac{L}{2} G 
+ 
\sum_{k=1}^L \xx_k\, E_k
\ ,
\label{17}
\\
|\vec \xx\rangle 
& := & 
( f_1^\dagger)^{\xx_1}
( f_2^\dagger)^{\xx_2}
\cdots 
( f_L^\dagger)^{\xx_L}
%\Big(\prod_{k=1}^L ( f_k^\dagger)^{\xx_k}\Big)
\,  |0\rangle
\ ,
\label{18}
\end{eqnarray}
where $\vec \xx :=(\xx_1,...,\xx_L)$ represents 
a vector with $L$ ``binary'' components $\xx_k\in\{0,1\}$,
and
where
\begin{eqnarray}
E_k & := & - J \cos(\pi k/(L+1)) - G
\ .
\label{19}
\end{eqnarray}
Furthermore,
$|0\rangle:=|\!\!\downarrow \!\cdots\!\downarrow\rangle$
denotes the 
%specific 
$L$-spin product state where every single 
spin is in the ``down'' state 
%with respect to the corresponding single-spin operator $s_l^z$
in the eigenbasis of $s_l^z$, i.e. 
$s_l^z |0\rangle=-\frac{1}{2}|0\rangle$ for all $l=1,...,L$.
Finally,
$f_l^\dagger$ and $f_k$ are fermionic creation- and
annihilation operators with the property 
$f_k|0\rangle = 0$ (zero vector) for all $k=1,...,L$.
Taking into account the anticommutation relations 
for those operators and the definition (\ref{18}),
one recovers by means of straightforward calculations
all the well-known relations in this context, 
for instance:
(i) The eigenvectors in Eq.~(\ref{18}) are orthonormalized \cite{f3}, i.e.,
\begin{eqnarray}
\langle \vec b' |\vec b\rangle = 
\delta_{\vec b'\vec b}
\ ,
\label{20}
\end{eqnarray}
where $\delta_{\vec b'\vec b}$ is unity if $\vec b'=\vec b$ 
and zero otherwise.
(ii) $f_{k}^\dagger f_{k}$ amounts to a particle number 
operator for any $k\in\{1,...,L\}$, meaning that
\begin{eqnarray}
f_{k}^\dagger f_{k}|\vec b\rangle = b_k |\vec b\rangle
\ .
\label{21}
\end{eqnarray}
(iii) $\langle \vec b| f_{k_1}^\dagger f_{k_2} |\vec b\rangle$ 
must vanish whenever $k_1\not =k_2$.

%Finally, 
In order to evaluate Eq.~(\ref{14}),
%for actual calculations, 
also the operators $V$ and $A$ must be expressed 
in terms of $f_k^\dagger$ and $f_k$.
Particularly simple examples are the 
single-spin operators $s_l^z$ appearing in Eq.~(\ref{1}),
for which one finds that
\begin{eqnarray}
%\sigma_l^z=2 c_l^\dagger c_l -1
s_l^z = c_l^\dagger c_l -1/2
\ ,
\label{22}
\end{eqnarray}
where
\begin{eqnarray}
c^\dagger_l:=\sum_{k=1}^L U_{kl}f^\dagger_k \ , \ \ c_l:=\sum_{k=1}^L U^\ast_{kl}f_k
\ ,
\label{23}
\end{eqnarray}
and where $U$ is a unitary matrix, 
which is at the heart of the above-mentioned Jordan-Wigner transformation,
and which in our present case is found to consist
of purely real matrix elements
\begin{eqnarray}
U_{kl} & := & \sqrt{\mbox{$\frac{2}{L+1}$}}\, \sin(\pi k l /(L+1))
\ .
\label{24}
\end{eqnarray}
Likewise, for the operators $s_l^{x,y}$ one finds that
%somewhat more involved form
\begin{eqnarray}
s_l^x & = & Y_{l}(c_l^\dagger+c_l)/2\ , \ \ s_l^y = Y_{l}(c_l^\dagger-c_l)/2i
\ ,
\label{25}
\end{eqnarray}
where 
\begin{eqnarray}
%Z_l & = & \prod_{k=1}^{l-1}(1 - 2c_k^\dagger c_k)
%\mbox{$Y_0:=1$ and $Y_{l+1}:= - 2s_l^z Y_l$ for $l\geq 1$.}
\mbox{$Y_1:=1$ and $Y_{l+1}:= (1-2c_l^\dagger c_l) Y_l$ for $l\geq 1$.}
\label{26}
\end{eqnarray}
Observing that any $V$ or $A$ can be obtained as suitable sums 
and products of those $s_l^{x,y,z}$, we thus have achieved our goal 
above Eq.~(\ref{24}) to express $V$ and $A$ in terms of $f_k^\dagger$ 
and $f_k$.

With these prerequisites at hand, the evaluation of the three thermal expectation values
on the right-hand side of Eq.~(\ref{14}) is in principle straightforward. 
%As a first example, we
To begin with, let us
consider the expectation value in Eq.~(\ref{7}).
Utilizing Eq.~(\ref{8}) and the eigenvalues and eigenvectors of $H$ from (\ref{17}) and (\ref{18})
to evaluate the trace in Eq.~(\ref{7}) 
yields
\begin{eqnarray}
\langle A \rangle_{\rm th}
& = &
Z^{-1}\sum_{\vec b} e^{-\beta E({\vec b})} \langle {\vec b}|A|{\vec b}\rangle
\ ,
\label{27}
\\
Z
& = &
\sum_{\vec b} e^{-\beta E({\vec b})}
\ ,
\label{28}
\end{eqnarray}
where 
\begin{eqnarray}
\sum_{\vec b} := \sum_{b_1=0}^1\sum_{b_2=0}^1\cdots\sum_{b_L=0}^1
\label{29}
\end{eqnarray}
denotes the sum over all the $2^L$ possible
vectors ${\vec b}:=(b_1,...,b_L)$ with $b_l\in\{0,1\}$.

Focusing on the example $A=s_l^z$ it follows with Eq.~(\ref{22}) that
\begin{eqnarray}
\langle s_l^z \rangle_{\rm th}
& = & 
\langle c_l^\dagger c_l \rangle_{\rm th}-1/2
\label{30}
\end{eqnarray}
and with Eqs.~(\ref{23}), (\ref{27}) that
\begin{eqnarray}
\langle c^\dagger_l c_l\rangle_{\rm th}
& = &
\sum_{k_1,k_2=1}^L U_{k_1l}U_{k_2l}^\ast \, \langle f_{k_1}^\dagger f_{k_2}  \rangle_{\rm th}
\ ,
\label{31}
\\
\langle f_{k_1}^\dagger f_{k_2}  \rangle_{\rm th}
& = &
Z^{-1}\sum_{\vec b} e^{-\beta E(\vec b)} \langle \vec b| f_{k_1}^\dagger f_{k_2} |\vec b\rangle
\ .
\label{32}
\end{eqnarray}
To further evaluate the right-hand side,  
we exploit that $\langle \vec b| f_{k_1}^\dagger f_{k_2} |\vec b\rangle=0$ 
whenever $k_1\not = k_2$ (see below Eq.~(\ref{21}))
and that $\langle \vec b| f_{k}^\dagger f_{k} |\vec b\rangle = b_k$
(see Eqs.~(\ref{20}) and (\ref{21})).
Together with Eqs.~(\ref{31}), (\ref{32}), and (\ref{28}), we thus obtain
\begin{eqnarray}
\langle c^\dagger_l c_l\rangle_{\rm th}
& = &
\sum_{k=1}^L |U_{kl}|^2 p_k
\ ,
\label{33}
\\
p_k
& := &
\frac{\sum_{\vec b} b_k\, e^{-\beta E({\vec b})}}{\sum_{\vec b} e^{-\beta E({\vec b})}}
\ .
\label{34}
\end{eqnarray}
The latter relation can be rewritten by means of Eqs.~(\ref{17}) and (\ref{28}) as
\begin{eqnarray}
p_k = -\beta^{-1}\frac{\partial}{\partial E_k}\ln Z
\ .
\label{35}
\end{eqnarray}
Finally, by observing Eqs.~(\ref{29}) and (\ref{17}) we can conclude that
\begin{eqnarray}
\sum_{\vec b} e^{-\beta E({\vec b})}
& = & 
e^{-\beta GL/2}\prod_{l=1}^L z_l
\ ,
\label{36}
\\
z_l 
& := &
\sum_{b_l=0}^1 e^{-\beta b_l E_l} = 1+e^{-\beta E_l}
\ .
\label{37}
\end{eqnarray}
Introducing this result into Eqs.~(\ref{28}) and (\ref{35}) implies
\begin{eqnarray}
p_k = f(E_k)
\label{38}
\end{eqnarray}
where
\begin{eqnarray}
f(E):=\frac{1}{e^{\beta E}+1}
\label{39}
\end{eqnarray}
is the Fermi function.
Together with Eqs.~(\ref{30}) and (\ref{33}) we thus obtain
\begin{eqnarray}
\langle s_l^z \rangle_{\rm th}
=
\sum_{k=1}^L |U_{kl}|^2 f(E_k) - 1/2 \ .
\label{40}
\end{eqnarray}
By exploiting the definition of $f(E)$ in Eq.~(\ref{39}) and the
unitarity property $\sum_{k=1}^L |U_{kl}|^2 = 1$ (see below Eq.~(\ref{23}))
this finally yields
\begin{eqnarray}
\langle s_l^z \rangle_{\rm th}
= \frac{1}{2}\sum_{k=1}^L |U_{kl}|^2 \, \tanh(-\beta E_k/2)
\ ,
\label{41}
\end{eqnarray}
where the $E_k$ are given by (\ref{19}) and the $U_{kl}$ by (\ref{24}).

The evaluation of Eq.~(\ref{27}) for other choices of $A$
%(see also below Eq.~(\ref{26}) and
%\PR{as well as the calculation of} 
and of
the time-dependent
thermal expectation values $\langle V\! A (t)\rangle_{\!\rm th}$
on the right-hand side of Eq.~(\ref{14}) can be
achieved by means of similar methods. 
The detailed calculations
and final results are provided in Ref. \cite{rei25}
and are not repeated here since they will not be 
of immediate relevance for
our subsequent 
considerations.

%%%%%%%%%%%%%%%%%%%%%%%%%%%%%%%%%%%%%%%%%%%%%%%%%%%%%%%
\section{Modifications for constrained initial conditions}
\label{s4}

Our objective in this section is to properly modify and extend the
approach from the previous section to cases where the initial and
thermal ensembles from Eqs.~(\ref{5}) and (\ref{8}) are replaced by their
constrained counterparts from (\ref{10}) and (\ref{11})
%, respectively.
with an arbitrary but fixed $a\in\{0,...,L\}$.

The first problem is that already Eqs. (\ref{14})-(\ref{16}) are no longer
valid, and the appropriate modification of their derivation is not 
immediately obvious.
Under the extra assumption that the perturbation $V$ in Eq.~(\ref{6})
commutes with the total spin $S_z$ from Eq.~(\ref{2}), 
such a modification has 
%in fact already 
been worked out in Sec. VI of Ref. \cite{rei24}.
A further generalization, which applies even when $V$ and $S_z$
do not commute, is provided in Appendix \ref{appA}.
The final result is that the definition in (\ref{14}) has to be replaced by
\begin{eqnarray}
C_{\! V\!\!A}(t)
& := & 
%\tr\{\rho_{can} V(t) A \} 
\langle V  P_a A (t)\rangle_{\!\rm th}
-
\langle V\rangle_{\!\rm th}
\langle A\rangle_{\!\rm th}
\ ,
\label{42}
\end{eqnarray}
while Eqs. (\ref{15}) and (\ref{16})
can then be taken over, 
including the discussion below
Eq. (\ref{16}).

The most obvious difference of this definition (\ref{42}) compared to the one in
(\ref{15}) is the extra projector $P_a$ on the right-hand side.
[%As detailed in Appendix \ref{appA}, 
One readily sees that this extra projector $P_a$ 
%on the right-hand side of (\ref{42}) is 
%in fact 
is redundant if $V$ or $A$ commutes with $S_z$,
but not in more general cases.]
A less obvious difference is that the modified definition of $\rho(0)$ 
and $\rho_{\rm can}$ in (\ref{10}) and (\ref{11}) are implicitly employed
in Eqs.~(\ref{7}), (\ref{8}) as well as in (\ref{42}).

As shown at the end of Appendix \ref{appA},
%(and in accordance with the discussion below Eq.~(\ref{11})),
a quite subtle further difference is that the value of the 
external field $G$ in Eq.~(\ref{1}) is entirely irrelevant
in Eq.~(\ref{42}) and thus in the corresponding 
approximation (\ref{15}),
in agreement with the property of the rigorous solution 
mentioned below Eq.~(\ref{11}).
Moreover, the validity and accuracy of the
approximation (\ref{15}) in our present (constrained) 
case is found to be independent of $G$
(see end of Appendix \ref{appA}), 
while in the original (unconstrained) case 
discussed below Eq.~(\ref{16}) 
the value of $G$ generally does play 
a significant role.

%%%%%%%%%%%%%%%%%%%%%%%%%%%%%%%%%%%%%%%%%%%%%%%%%%%%%%%
%\subsection{Step 2}
%\label{s42}

Taking for granted Eq. (\ref{15}), but now employing 
the modified definition from (\ref{42}), our next objective 
is to evaluate the quantities on the right-hand side 
of Eqs. (\ref{42}) and (\ref{16}).
Focusing again on the XX-model (\ref{1}),
exactly the same formalism as in 
Eqs.~(\ref{17})-(\ref{26}) can be 
taken over in order to evaluate 
those quantities.
As before, let us first focus on the thermal expectation
value in Eq.~(\ref{7}), but now employing the definition 
(\ref{11}) instead of (\ref{8}).
Our 
first observation is that the total spin $S_z$ from Eq.~(\ref{2}) 
can be rewritten by means of Eqs.~(\ref{22}), (\ref{23}) and 
the unitarity property $\sum_{l=1}^L U^\ast_{jl} U_{kl} = \delta_{jk}$ 
(see below Eq.~(\ref{23})) as
\begin{eqnarray}
S_z=\sum_{k=1}^L f^\dagger_k f_k - L/2
\ .
\label{43}
\end{eqnarray}
Together with Eqs.~(\ref{21}) it follows that
\begin{eqnarray}
S_z|\vec b\rangle =(\sum_{k=1}^L b_k -L/2)|\vec b\rangle
\ ,
\label{44}
\end{eqnarray}
i.e., every energy eigenvector $|\vec b\rangle$ from (\ref{18}) is 
also an eigenvector of $S_z$.
Recalling the definition of the projectors $P_a$ above
Eq.~(\ref{9}), we  thus can conclude that
\begin{eqnarray}
P_a = 
\sum_{\vec b\, | a} |\vec b\rangle\langle\vec b|
\label{45}
\end{eqnarray}
where $\sum_{\vec b\, | a}$ denotes the sum over all  binary vectors 
%${\vec b}:=(b_1,...,b_L)\in\{0,1\}^{\otimes L}$
${\vec b}$
which satisfy the additional condition
\begin{eqnarray}
\sum_{k=1}^L b_k=a
\ .
\label{46}
\end{eqnarray}
Taking into account the discussion around
% Eq. (\ref{9}) and around 
Eqs.~(\ref{17})-(\ref{19}),
we finally can infer that Eqs.~(\ref{27}) and (\ref{28}) 
now assume the modified form
\begin{eqnarray}
\langle A \rangle_{\rm th}
& = &
Z^{-1}\sum_{\vec b\, | a} e^{-\beta E({\vec b})} \langle {\vec b}|A|{\vec b}\rangle
\ ,
\label{47}
\\
Z
& = &
\sum_{\vec b\, | a} e^{-\beta E({\vec b})}
\ .
\label{48}
\end{eqnarray}
Likewise, focusing on $A=s_l^z$, we recover again the same
equations as in (\ref{30})-(\ref{35}) except that
the ``unconstrained'' sums $\sum_{\vec b}$
must now be replaced by their constrained 
counterparts $\sum_{\vec b\, | a}$.

%%%%%%%%%%%%%%%%%%%%%%%%%%%%%%%%%%%%%%%%%%%%%%%%%%%%%%%
\section{Darwin-Fowler method}
\label{s5}

In contrast to the unconstrained partition function
in Eq.~(\ref{36}), the evaluation of its constrained
counterpart in Eq.~(\ref{48}) is a non-trivial task,
which we address in 
%the next 
this
section.

Rewriting the Hamiltonian (\ref{1}) in terms of the Jordan-Wigner transformed 
fermionic creation- and annihilation operators $f_l^\dagger$ and $f_k$ 
(see Eqs.~(\ref{17})-(\ref{23})), one arrives at an equivalent model of 
non-interacting Fermions, while the conserved quantity from Eq.~(\ref{2})
assumes the meaning of a particle number operator,
see for instance 
Refs.~\cite{cru81,sto92,sto95,der00,bar70,bar71,lie61,rei25} 
for a more detailed account of these well-established concepts.
Accordingly, the constrained and unconstrained sums in Eqs.~(\ref{48}) and 
(\ref{28}) may be viewed as the corresponding canonical and grand 
canonical partition functions of an ideal (non-interacting) fermi gas.
In contrast to the grand canonical sum, evaluating the canonical
sum is known to be a non-trivial task, and
the method of Darwin and Fowler is an established general 
framework to solve this type of problem
%\cite{DF}.
\cite{DF1,DF2,DF3,DF4,DF5}.
Since our specific problem at hand has to our knowledge not be
fully worked out before, and since certain details of the general 
method have in our opinion not been explained before 
in an entirely satisfying way (and were therefore even questioned 
e.g. in \cite{gui11}), we here provide a largely self-contained account
of such an approach for our present specific case
(see also last paragraph of this section).

Our starting point is the function
\begin{eqnarray}
%R(z):=\sum_{\vec b} z^{\sum_{k=1}^L b_k} e^{-\beta\sum_{k=1}^L b_k E_k}
R(z):=\sum_{\vec b} z^{b_1+...+b_L} e^{-\beta (b_1 E_1+...+b_LE_L)}
%R(z):=\sum_{\vec b} \prod_{k=1}^L z^{b_k} e^{-\beta b_k E_k}
\ ,
\label{49}
\end{eqnarray}
where $z\in\CC$ and the sum over $\vec b$ is defined in Eq.~(\ref{29}).
Later, $L$ and $E_k$ will be identified with the system size and the energies
from Eq.~(\ref{19}), respectively, but for the moment they may still be
arbitrary.
Exploiting Eq.~(\ref{29}) it follows that
\begin{eqnarray}
R(z)=\sum_{b_1=0}^1 z^{b_1} e^{-\beta b_1 E_1} \cdots \sum_{b_L=0}^1 z^{b_L} e^{-\beta b_L E_L} 
\ ,
\label{50}
\end{eqnarray}
and thus
\begin{eqnarray}
R(z) & = & \prod_{k=1}^L g_k(z)
\ ,
\label{51}
\\
g_k(z) & := & 1+z e^{-\beta E_k}
\ .
\label{52}
\end{eqnarray}
Next, let us define the generalized Kronecker-symbol $\delta(\vec b,a)$
% is defined 
as unity if $\vec b$ satisfies (\ref{46}) and as zero otherwise.
It follows that
\begin{eqnarray}
\sum_{a=0}^L \delta(\vec b,a) = 1
\label{53}
\end{eqnarray}
for any given $\vec b$, and that Eq. (\ref{48}) can be rewritten as
\begin{eqnarray}
Z=\sum_{\vec b} \delta(\vec b,a)\,  e^{-\beta E({\vec b})}
\ .
\label{54}
\end{eqnarray}
Multiplying the right-hand side of (\ref{49}) by (\ref{53}), one can infer that
\begin{eqnarray}
R(z) & = & \sum_{a=0}^L z^a \, R_a
\ ,
\label{55}
\\
R_a & := & \sum_{\vec b} \delta(\vec b,a)  \, e^{-\beta (b_1 E_1+...+b_LE_L)}
\ .
\label{56}
\end{eqnarray}
Together with Eqs.~(\ref{56}) and (\ref{17}), it then follows that
\begin{eqnarray}
Z=e^{-\beta LG/2}\, R_a
\ .
\label{57}
\end{eqnarray}
Accordingly, our next goal is to determine the quantities $R_a$.
We also may recall that $a$ in Eq.~(\ref{48}) is considered as arbitrary but fixed,
hence the same applies to Eqs.~(\ref{54}) and (\ref{57}).
%is considered as arbitrary but fixed. In the same sense, upon comparison 

%\PR{Ab hier viele \"Anderungen}

By utilizing Eq.~(\ref{55}), one readily verifies that
\begin{eqnarray}
\int_{-\pi}^{\pi} dt\, e^{-iat} \, R(e^{it})
= 2\pi R_a
\label{58}
\end{eqnarray}
for any $a\in\{0,...,L\}$ 
%and $r\in\RR$
%for any $r\in\RR$ and $a\in\{0,...,L\}$ (see also (\ref{9})).
\cite{f1}.
%Assuming that $r\not=0$, 
%we iinally rewrite (\ref{58}) as
We thus obtain
\begin{eqnarray}
R_a & = & \frac{1}{2\pi} \int_{-\pi}^{\pi} dt\, Q(t)
\ ,
\label{59}
\\
Q(t) & := &e^{-iat} \,  R(e^{it})
\ ,
\label{60}
\end{eqnarray}
where the dependence of $Q(t)$ on $a$ has been omitted 
(as before, we may consider $a$ as arbitrary but fixed).

%%%%%%%%%%%%%%%%%%%%%%%%%%%%%%%%%%%%%%%%%%%%%%%%%%%%%%%
\begin{figure}
\hspace*{-0.4cm}
\includegraphics[scale=0.85]{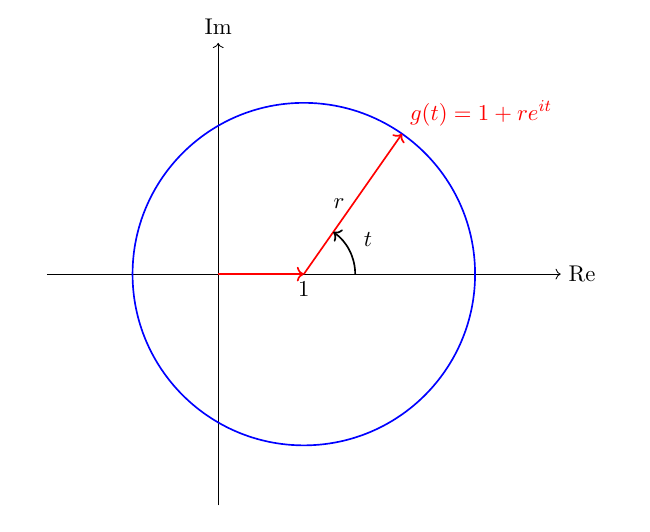}
\caption{
\LD{Red: The function $g(t)$ from Eq.~(\ref{60a})
in the complex plane for $r\simeq  2$ 
and $t \simeq \pi/4$.
Blue: Graph of 
%the function 
$g(t)$ 
for $t\in[-\pi,\pi]$.}
}
\label{fig1}
\end{figure}
%%%%%%%%%%%%%%%%%%%%%%%%%%%%%%%%%%%%%%%%%%%%%%%%%%%%%%%

\LD{In view of Eqs. (\ref{51}), (\ref{52}), the function $R(e^{it})$
on the right-hand side of (\ref{60}) is a product of functions
of the form 
\begin{eqnarray}
g(t):= 1+re^{it}
\label{60a}
\end{eqnarray}
with $r=e^{-\beta E_k}$.
We thus can focus on $r\in\RR^+$,
and in view of Eq.~(\ref{59}) we can and will
restrict ourselves to $t\in[-\pi,\pi]$.
By looking at Fig.~\ref{fig1}, the following 
general features of $g(t)$ are quite evident:
The absolute value $|g(t)|$
is a strictly monotonically decreasing 
function of $t$ for $t\in [0,\pi]$, 
and strictly monotonically increasing 
for $t\in [-\pi,0]$.
Thus, $|g(t)|$ assumes its (unique, global)
maximum at $t=0$ and its minimum at $t=\pm\pi$.
More precisely speaking,
Fig.~\ref{fig1} exemplifies the case $r>1$, but 
the same properties can be readily inferred from
analogous figures 
%also in the cases 
for $r =1$ and $r\in(0,1)$.
From the same figures one 
%moreover can readily infer
can moreover deduce
that $g(t)$ and thus $|g(t)|$ must be non-zero for 
all $t\in[-\pi,\pi]$ 
with the exception of the case $r=1$ in combination 
with $t=\pm\pi$.
Recalling that $r=e^{-\beta E_k}$ (see above), 
the latter exception corresponds to $\beta E_k=0$.
Observing Eqs. (\ref{51}) and (\ref{60}), the same 
properties are inherited by $|Q(t)|$ and $Q(t)$, respectively:
$|Q(t)|$ assumes its  (unique, global)
maximum at $t=0$,  its minimum at 
$t=\pm\pi$, and is a strictly monotonic function of $t$ 
in between those extrema.
Moreover, $Q(t)$ and thus $|Q(t)|$ is non-zero for
all $t\in[-\pi,\pi]$ with the exception of $t=\pm\pi$
in cases where $\beta E_k=0$ for at least one $k$.
Finally, it seems reasonable to expect that
for large $L$ the product of many such functions $|g(t)|$
in Eq.~(\ref{51}), each with a unique, global
maximum at $t=0$,  
will lead via Eq.~(\ref{60}) to a very sharp global 
maximum of 
%$|R(re^{it})|$ and 
$|Q(t)|$ at $t=0$,
and that therefore only a small neighborhood of $t=0$ 
will notably contribute to the integral in Eq.~(\ref{59}).}

To substantiate these ideas in a mathematically more careful way,
our first observation is that we still have the freedom of how
to choose $G$ in Eq.~(\ref{19})
(see also the discussion below Eq.~(\ref{11})).
For reasons that will become clear shortly,
let us try to choose $G$ such that $t=0$ is 
not only a maximum of the absolute value of 
$Q(t)$, but also that the (complex valued) derivative of
$Q(t)$ 
%must vanish 
vanishes at $t=0$.
In other words, our goal is to choose $G$ such that
\begin{eqnarray}
%\frac{d Q(0)}{d t} = 0
\dot Q(0) = 0
\ .
\label{61}
\end{eqnarray}
%where the dot indicates a derivative with respect to $t$.
Recalling that all $g_k(re^{it})$ are non-zero 
[at least for all $t\in(-\pi,\pi)$],
it follows with Eqs.~(\ref{51}) and (\ref{52}) that
\begin{eqnarray}
%\frac{d}{dt} R(re^{it})
\dot R(e^{it})
=
R(e^{it})\sum_{k=1}^L \frac{i e^{it-\beta E_k}}{1 + e^{it-\beta E_k}}
\label{62}
\end{eqnarray}
and with Eq.~(\ref{60}) that
\begin{eqnarray}
%\frac{d Q(t)}{d t} 
\dot Q(t) 
= 
i Q(t) 
\left[-a + \sum_{k=1}^L
% \frac{e^{-\beta E_k}}{1+r e^{-\beta E_k}} 
% \frac{i r e^{it-\beta E_k}}{1+r e^{it-\beta E_k}}
 \frac{1}{e^{\beta E_k-it}+1}
\right]
\ .
\label{63}
\end{eqnarray}
Recalling that $Q(0)\not=0$, our requirement
(\ref{61}) implies that the quantity between the 
square brackets must be zero for $t=0$,
yielding
\begin{eqnarray}
a= \sum_{k=1}^L f(E_k)
\ ,
\label{64}
\end{eqnarray}
where $f(E)$ is the Fermi function from Eq.~(\ref{39}).
Observing that $f(E)$ is a strictly
monotonically decreasing function of $\beta E$,
approaching zero for $\beta E\to\infty$ and
unity for $\beta E\to-\infty$, it follows that
there indeed exists a unique 
%(finite) 
solution
$G\in \RR$ of Eq.~(\ref{64})
for any given $a\in\{1,...,L-1\}$ and 
$\beta\in \RR\setminus 0$
%(throghout the paper we tacitly exclude $\beta=\pm\infty$).
(as mentioned at the end of Sec.~\ref{s2},  we
exclude $\beta=0$ and $\beta\to\pm\infty$).
The remaining cases $a=0$ and $a=L$
%(see also Eq. (\ref{9})) 
formally correspond to $\beta G\to \infty$ and 
$\beta G \to -\infty$, respectively,
and will be excluded later on (see below Eq.~(\ref{67})).

This choice of $G$ has an interesting physical interpretation.
On the one hand, the expectation value of $S_z$ from Eq.~(\ref{2}) in the
(unconstrained) canonical Gibbs ensemble (\ref{8})
follows by summing in Eq.~(\ref{40}) over all $l=1,...,L$.
Exploiting the unitarity property
$\sum_{l=1}^L |U_{kl}|^2=1$ (see below (\ref{23}))
and Eq.~(\ref{64})
we thus obtain
\begin{eqnarray}
\langle S^z \rangle_{\rm th} 
=
\sum_{k=1}^L  f(E_k) -L/2= a-L/2
\ .
\label{65}
\end{eqnarray}
%where we exploited Eqs.~(\ref{64}) and (\ref{66}) in the last step.
On the other hand, the value $a-L/2$ on the
right-hand side of Eq.~(\ref{65}) coincides with the 
%above mentioned 
constant value of $S_z$ within any given eigenspace $\hr_a$, 
see in and around Eq.~(\ref{9}).
In conclusion, our requirement that 
%Eqs.~(\ref{64}) and (\ref{66})
Eq.~(\ref{64}) 
%with $\tilde G=0$ 
must be fulfilled is tantamount to
choosing $G$ such that the unconstrained canonical
expectation value $\langle S^z \rangle_{\rm th}$
coincides with the eigenvalue of $S_z$ within
the considered eigenspace $\hr_a$,
which, in turn, can be readily identified with the expectation 
value of $S_z$ in the constrained canonical ensemble.

The next key question is how all these quantities behave
upon changing the system size $L$, and, in particular, how a 
meaningful thermodynamic limit $L\to\infty$ can be defined.
To begin with, when comparing systems of different sizes $L$ 
with each other, it is 
%meaningfull 
physically natural
to require that the total spin
from Eq.~(\ref{2}) divided by $L$ should exhibit comparable physical
properties (for instance expectation values) rather than the
total spin itself.
In the same vein, the value of $a$ divided by $L$ rather 
than $a$ itself should be kept (approximately) constant
(see also above Eq.~(\ref{9})).
More precisely, for any given $L$ the integer $a$ should 
be chosen such that $a/L$ is as close as 
possible to some preset reference value $\alpha\in[0,1]$.
In particular, $a/L$ thus converges towards $\alpha$ in the 
thermodynamic limit $L\to\infty$.
In this vein, we henceforth take for granted 
that 
\begin{eqnarray}
a=\alpha L
\label{66}
\end{eqnarray}
amounts to an asymptotically exact approximation
%with an arbitrary but fixed ($L$-independent) $\alpha\in[0,1]$
for an arbitrary but fixed ($L$-independent) $\alpha\in[0,1]$.
Moreover, we observe that $\alpha=0$
implies $a=0$, with a corresponding one-dimensional
eigenspace $\hr_0$ (see above Eq.~(\ref{9})).
Hence, the initial state in Eq.~(\ref{11}) is given by an single 
eigenstate of $H$, whose time-evolution is trivial.
Therefore we exclude $\alpha=0$ from now on,
and similarly for $\alpha=1$, i.e., we focus on
\begin{eqnarray}
\alpha \in (0,1)
\ .
\label{67}
\end{eqnarray}
Incidentally, this also excludes the cases 
$\beta G\to\pm\infty$ discussed below Eq.~(\ref{64}).

Focusing on sufficiently large $L$, the approximation (\ref{66})
becomes arbitrarily good, and 
%(\ref{64}) can be rewritten together with  Eqs.~(\ref{19}) and (\ref{66})
Eq.~(\ref{64}) can be rewritten together with  Eqs.~(\ref{19})
%and the discussion above (\ref{65}) 
as
\begin{eqnarray}
\alpha = \frac{1}{L}  \sum_{k=1}^L f(-J\cos(\pi k/(L+1)) - G)
\ .
\label{68}
\end{eqnarray}
%where $f(E)$ is the Fermi function from Eq.~(\ref{39}).
Moreover, for 
%sufficiently 
large $L$ the sum can be approximated 
%arbitrarily well 
by and integral, yielding
\begin{eqnarray}
\alpha = \int_0^1 dx\,  f(-J\cos(\pi x) - G)
\ .
\label{69}
\end{eqnarray}
In fact, this approximation becomes asymptotically exact
in the thermodynamic limit $L\to\infty$.
Similarly as below (\ref{64}) it moreover follows that 
Eq.~(\ref{69}) has a unique solution 
$G\in\RR$ for any preset $\alpha \in (0,1)$. 
%from (\ref{67}).
In turn, every given $G\in\RR$ gives rise to a unique 
$\alpha\in (0,1)$.

As announced below Eq.~(\ref{60}), 
we are now in  the position to show and exploit that 
the integrand $Q(t)$ in Eq.~(\ref{59}) exhibits a very sharp 
maximum $t=0$.
More technically speaking, we can
%we are now in the position to 
evaluate the integral in Eq.~(\ref{59}) by means of a saddle 
point approximation as follows.
In a first step, we rewrite $Q(t)$ as 
\begin{eqnarray}
Q(t) = e^{q(t)}
\label{70}
\end{eqnarray}
with $q(t):=\ln Q(t)$, where $\ln(z)$ is the (complex)
logarithm with a branch cut along the negative real 
axis.
In doing so, we recall that $Q(t)$ is nonzero for all
$t\in[-\pi,\pi]$ with the possible exception of $t=\pm\pi$,
see below Eq.~(\ref{60}).
In the latter case, $q(t)$ diverges to minus infinity 
as $t\to\pm\pi$ without
entailing any problems with respect to the integral 
in Eq.~(\ref{59}).
In a second step we rewrite $q(t)$ as
\begin{eqnarray}
%q(t)=q(0)+t dq(0)/dt + (t^2/2) d^2q(0)/dt^2 + \ord(t^3)
q(t)=q(0)+t\, \dot q(0) + t^2\, \ddot q(0)/2 + \ord(t^3)
\ .
\label{71}
\end{eqnarray}
Exploiting $q(t)=\ln Q(t)$ and Eqs.~(\ref{51}), (\ref{52}), (\ref{60})
it follows that
\begin{eqnarray}
q(0)=\sum_{k=1}^L \ln(1+e^{-\beta E_k})
\ .
\label{72}
\end{eqnarray}
Similarly, we can conclude from Eq.~({\ref{63}) that
\begin{eqnarray}
\dot q(t) 
= 
i \left[-a + \sum_{k=1}^L
 \frac{1}{e^{\beta E_k-it}+1}
\right]
\ .
\label{73}
\end{eqnarray}
and with Eq.~(\ref{61}) that $\dot q(0)=0$.
Upon differentiating Eq.~(\ref{73}) once again
one furthermore obtains
\begin{eqnarray}
& & 
%\frac{d^2 Q(0)}{d t^2}  
\ddot q(0)
= -  \gamma\, L  
\ ,
\label{74}
\\
& & 
\gamma := \frac{1}{L}
\sum_{k=1}^L  \frac{e^{\beta E_k}}{[e^{\beta E_k }+1]^2}
%\nonumber
%\\
%& = &
=
\frac{1}{4L}
\sum_{k=1}^L  
%\frac{1}{\cosh^2(\beta \frac{E_k}{2})}
\frac{1}{\cosh^2(\frac{\beta E_k}{2})}
%\frac{1}{\cosh^2(\beta E_k/ 2)}
\ . \ \
\label{75}
\end{eqnarray}
By means of a similar line of reasoning as in Eqs.~(\ref{68}) and (\ref{69}), 
this yields the asymptotically exact large-$L$ approximation
\begin{eqnarray}
\gamma = \frac{1}{4} \int_0^1 dx\, 
\frac{1}{\cosh^2\left(\beta \frac{J\cos(\pi x)+  G}{2} \right)}
%\frac{1}{\cosh^2 (\beta[J\cos(\pi x)+  G]/2 )}
\ . \ \
\label{76}
\end{eqnarray}
Together with Eq.~(\ref{70}) we thus can rewrite 
(\ref{59}) in the form
\begin{eqnarray}
R_a & = & \frac{e^{q(0)}}{2\pi} \int_{-\pi}^{\pi} dt\, e^{-t^2\gamma L/2+ \ord(t^3)}
\ .
\label{77}
\end{eqnarray}
For sufficiently large $L$, the quantity $\gamma$ becomes 
$L$-independent according to Eq.~(\ref{76}).
By means of analogous calculations as before, one
finds that also the $\ord(t^3)$ term in Eq.~(\ref{77})
grows asymptotically linearly with $L$.
Therefore, only a small neighborhood around $t=0$ of the order
$L^{-1/2}$ notably contributes to the integral in Eq.~(\ref{77}), and
within this small neighborhood the $\ord(t^3)$ term can be 
neglected.
Finally, we recall the monotonicity properties of $Q(t)$
below Eq.~(\ref{60}), hence analogous properties  
are inherited via (\ref{70}) by the integrand in Eq.~(\ref{77}).
Therefore, the above approximation within a small 
neighborhood of $t=0$ can be extended to the entire 
integration domain and then this domain can be 
extended to the entire real axis,
entailing only exponentially small inaccuracies.
Altogether this amounts to the above announced 
saddle point approximation
%we thus arrive at the approximation
\begin{eqnarray}
R_a & = & \frac{e^{q(0) }}{\sqrt{2\pi}}\sqrt{\gamma L}
\ ,
\label{78}
\end{eqnarray}
which becomes asymptotically exact in the thermodynamic 
limit $L\to\infty$.
A more careful, but otherwise straightforward 
analysis reveals that the neglected (relative) error 
of this approximation decreases as $1/L$.

In passing we note that, similarly as in Eqs. (\ref{69}) 
and (\ref{76}), we can again deduce from Eqs.~(\ref{19}) and (\ref{72})
the large-$L$ asymptotics
\begin{eqnarray}
q(0) & = &  L \int_0^1 dx \, \ln(1+e^{\beta[J\cos(\pi x)+  G]})
\ .
\label{79}
\end{eqnarray}
However, the original Eq.~(\ref{72}) actually turns out to
be often more useful than this approximation (\ref{79}).

In hindsight, our present implementation of the Darwin-Fowler method
differs notably from more traditional approaches
\cite{DF1,DF2,DF3,DF4,DF5} in two important respects:
First, when utilizing the saddle point approximation
we verified that $t=0$ is not only a local but
also a global maximum of the integrand 
(see around Eqs.~(\ref{70}) and (\ref{78})).
Second, we found that things become simpler 
without employing complex analysis and, in particular,
the residue theorem (see around Eq.~({58})).

%%%%%%%%%%%%%%%%%%%%%%%%%%%%%%%%%%%%%%%%%%%%%%%%%%%%%%%
\section{Remaining steps}
\label{s6}

As mentioned at the end of Sec.~\ref{s4}, we succeeded in the
previous section in evaluating the constrained partition 
function $Z$ from Eq. (\ref{48}). Namely, by combining 
Eqs.~(\ref{78}) and (\ref{57}), we arrive at the 
asymptotically exact large-$L$
approximation
\begin{eqnarray}
Z = \sqrt{\gamma L/2\pi}\, e^{q(0) - \beta LG/2}
\ ,
\label{80}
\end{eqnarray}
complemented by Eqs.~(\ref{19}), (\ref{75}) and (\ref{72}),
or, for asymptotically large $L$, by Eqs.~(\ref{76}) and (\ref{79}).
Similarly as below Eq.~(\ref{78}), the relative error 
of this approximation decreases again as $1/L$.
Moreover, for any given $a$ in Eq.~(\ref{48}), the 
%quantities $G$ and $\alpha$ are the unique solutions of Eqs.~(\ref{66}) and (\ref{68}),
quantity $G$ is the unique solution of 
%Eqs.~(\ref{64}) and (\ref{66})
Eq.~(\ref{64}),
while the corresponding large $L$-asymptotics is detailed in 
and around Eqs.~(\ref{66})-(\ref{69}).
In particular, this choice of $G$ implies that 
the expectation value in the unconstrained Gibbs 
ensemble on the left-hand side of Eq.~(\ref{65}) coincides
with the preset eigenvalue of $S_z$ on the right-hand 
side of Eq.~(\ref{65}), and thus with the expectation value
of $S_z$ in the constrained thermal ensemble 
(\ref{11}).

Given that the partition function $Z$ is now available,
the expectation value of the observable $A=s_l^z$ then
follows again by means of Eqs. 
(\ref{30}), (\ref{33}), and (\ref{35}),
see also below Eq.~({46}).
To evaluate the derivative on the right-hand side of 
Eq.~(\ref{35}), we can employ Eq. (\ref{80}) 
to conclude \cite{f2} that
\begin{eqnarray}
\frac{\partial}{\partial E_k}\ln Z = 
\frac{\partial q(0)}{\partial E_k} + \frac{1}{2\gamma}\frac{\partial \gamma}{\partial E_k}
\label{81}
\end{eqnarray}
apart from corrections of the order of $1/L$ (see below Eq.~({80})).
Next, we can infer from Eqs. (\ref{39}) and (\ref{72}) that
\begin{eqnarray}
\frac{\partial q(0)}{\partial E_k} = -\beta f(E_k)
\ ,
\label{82}
\end{eqnarray}
while Eq.~(\ref{75}) implies
\begin{eqnarray}
\frac{\partial \gamma}{\partial E_k}
=
-\frac{\beta}{4L}\frac{\sinh(\frac{\beta E_k}{2})}{\cosh^3(\frac{\beta E_k}{2})}
\ .
\label{83}
\end{eqnarray}
For large $L$, the right-hand side of (\ref{83}) approaches zero
as $1/L$, while $\gamma$ approaches a non-vanishing limit
according to Eq.~(\ref{76}). 
Hence, the last term in Eq.~(\ref{81}) is negligible for large $L$,
yielding with (\ref{35}) and (\ref{82}) the same result as in Eq.~(\ref{38}).
Finally, we thus recover once again the same results as in
Eqs.~(\ref{40}) and (\ref{41}), except that they amount no longer 
to exact equalities but rather to approximations which only become 
exact for $L\to\infty$.
Moreover, the neglected finite-$L$ corrections 
are predicted to decrease as $1/L$.

In brief, the unconstrained and constrained thermal expectation values 
of $A=s_l^z$ are found to coincide in the thermodynamic limit $L\to\infty$
provided the expectation values of the total spin $S_z$ are made
to coincide by 
%properly choosing the conjugate field $G$ in Eq.~(\ref{1}).
choosing the conjugate field $G$ in Eq.~(\ref{1})
such that Eq.~(\ref{64}) is fulfilled.

By means of an analogous 
%(but somewhat longer) calculation one finds \LD{\cite{f4}}
line of reasoning, one finds that the same conclusion remains 
true for the unconstrained and constrained thermal 
expectation values $\langle V\! A (t)\rangle_{\!\rm th}$ and 
$\langle V P_a A (t)\rangle_{\!\rm th}$
on the right-hand side of Eqs.~(\ref{14}) and (\ref{42}), respectively,
provided we restrict ourselves to perturbations $V$ and 
observables $A$ of the form
\begin{eqnarray}
V=s_\nu^z\, ,\ \ A= s_\mu^z
\label{84}
\end{eqnarray}
with $\nu,\mu\in\{1,...,L\}$.
In essence, the reason is as follows.

According to Eqs.~(\ref{30}) and (\ref{33}), 
to evaluate $\langle s_l^z \rangle_{\rm th}$ a key role
was played by the quantities $p_k$ in Eq.~(\ref{34}),
which in turn 
%could be connected with 
could be inferred from the partition function $Z$ 
%from Eq.~(\ref{28}) 
via Eq.~(\ref{35}).
Moreover, all the sums $\sum_{\vec b}$, for instance 
in Eq.~(\ref{34}), had to be replaced by $\sum_{\vec b | a}$
in the constrained setup, see e.g. Eqs.~(\ref{47})
and (\ref{48}).
Finally, the main implication of the Darwin-Fowler 
method was that the partial derivatives of $Z$ in  
Eq.~(\ref{35}) were (approximately) equal in the 
constrained and unconstrained cases,
and hence the same conclusion was inherited by
the quantities  $\langle s_l^z \rangle_{\rm th}$.
In the same vein, and as worked out in more detail
in Appendix B.1 of  Ref.~\cite{rei25},
to evaluate $\langle V\! A (t)\rangle_{\!\rm th}$
a key role is played by the quantities
\begin{eqnarray}
p_{k,l}
& := &
\frac{\sum_{\vec b} b_k b_l \, e^{-\beta E({\vec b})}}{\sum_{\vec b} e^{-\beta E({\vec b})}}
\ ,
\label{85}
\end{eqnarray}
which again can be readily seen to be determined by
the partition function $Z$ via
\begin{eqnarray}
p_{k,l} = p_k \, p_l + \beta^{-2}\frac{\partial^2}{\partial E_k\partial E_l}\ln Z
\label{86}
\end{eqnarray}
if $k\not=l$ (otherwise $p_{k,k}=p_k$).
For similar reasons as before, these quantities are again 
(approximately) equal in the constrained and unconstrained 
cases, and hence the same conclusion is inherited by
$\langle V\! A (t)\rangle_{\!\rm th}$ and 
$\langle V P_a A (t)\rangle_{\!\rm th}$
on the right-hand side of Eqs.~(\ref{14}) and (\ref{42}), 
respectively.

As a consequence, the corresponding, previously obtained 
analytical results for Eqs.~(\ref{15}) and (\ref{16}) in the unconstrained 
case from Ref. \cite{rei25} can be employed in our present, 
constrained case, yielding
\begin{eqnarray}
\langle s_\mu^z \rangle_t - \langle s_\mu^z\rangle _{\rm th}
& = & 
g \beta \!
%\sum_{m,n=1}^L  U_{m\nu} U_{n \nu} U_{m \mu} U_{n \mu}  f_{mn} \, e_{mn}(t)
\sum_{k,l=1}^L
e^{i( E_l- E_k )t} f_{kl}\, U_{kl}^{\nu\mu}
\ ,
\ \ \ \ \ \ 
\label{87}
\\
 f_{kl}
& := & 
\frac{\tanh(\beta  E_k/2)-\tanh(\beta  E_l/2)}{2\beta( E_k- E_l)}
\ ,
\label{88}
\\
U_{kl}^{\nu\mu} & := & U_{k \nu} U_{l \nu} U_{k \mu} U_{l \mu}
\ ,
\label{89}
\end{eqnarray}
where the quantities $E_k$ and $U_{kl}$ are defined in 
Eqs.~(\ref{19}) and (\ref{24}), respectively,
the value of $G$ in Eq.~(\ref{19}) is determined via (\ref{64}),
and where $f_{kk}=1/4$ follows from Eq.~(\ref{88}) when
$E_k\to E_l$.
We also recall that besides the validity conditions for this 
approximation discussed below Eqs.~(\ref{16}) and (\ref{42}),
%it is moreover assumed that the system size $L$ is sufficiently large. (see below Eq. (\ref{83})).
we moreover neglected finite-$L$ corrections on the right-hand side of Eq.~(\ref{87})
which are found, similarly as below Eq.~(\ref{83}), to asymptotically decrease as $1/L$.

%%%%%%%%%%%%%%%%%%%%%%%%%%%%%%%%%%%%%%%%%%%%%%%%%%%%%%%
\subsection{Main implications}
\label{s61}

The first and foremost implication of our above results
is the occurrence of thermalization. Again, the detailed line of
reasoning has already been worked out in Ref.~\cite{rei25},
and is therefore only briefly summarized here.
Denoting by $\overline{f(t)}:=\lim_{t\to\infty}\frac{1}{t}\int_0^t ds f(s)$
the long-time average of any given function $f(t)$, one readily
sees that $\overline{e^{iat}}$ equals unity for $a=0$ and zero for
any other $a\in\RR$. 
Furthermore, Eq.~(\ref{19}) implies that $E_l-E_k\not =0$ 
whenever $k\not=l$.
Therefore, only the summands with $k=l$ contribute to the 
long-time average in Eq.~(\ref{87}).
Exploiting in Eq. (\ref{89}) the unitarity property of the $U_{kl}$'s 
(see below Eq.~(\ref{23})), and recalling that $f_{kk}=1/4$ 
(see below Eq.~(\ref{89})),
%a straightforward calculation yields 
one arrives after a straightforward calculation 
at the result~\cite{rei25}
\begin{eqnarray}
\left| \overline{\langle s_\mu^z \rangle_t} - \langle s_\mu^z\rangle _{\rm th} \right|
\leq
|g\beta|/L
\ .
\label{90}
\end{eqnarray}
By means of a similar but somewhat longer calculation one can
furthermore show that \cite{rei25}
\begin{eqnarray}
\overline{\left(\langle s_\mu^z \rangle_t -\overline{\langle s_\mu^z \rangle_t}\right)^2}
\leq (g\beta)^2/L
\ .
\label{91}
\end{eqnarray}
Focusing on 
%sufficiently 
large $L$ (thermodynamic limit),
it follows that $\langle s_\mu^z \rangle_t$ 
must stay close to $\overline{\langle s_\mu^z \rangle_t}$
for the vast majority of all times $t$.
Moreover, $\overline{\langle s_\mu^z \rangle_t}$ must approach
the thermal equilibrium value $\langle s_\mu^z\rangle _{\rm th}$
according to Eq.~(\ref{90}). 
Altogether, one can conclude \cite{rei25} 
that the system exhibits re-thermalization
(see also 2nd paragraph in Sec. \ref{s1}).

Next we address some important symmetry properties of our above findings.
Observing that the right-hand sides of Eqs.~(\ref{88}) and (\ref{89}) 
are invariant under an exchange of the indices $k$ and $l$,
one can conclude that the right-hand side of Eq.~(\ref{87})
is a purely real-valued function of $t$, and must moreover be
symmetric under time inversion.
%i.e., only the real part of $e^{i( E_{n}- E_{m})t}$ actually counts.
Next we observe that
\begin{eqnarray}
\sum_{k=1}^L c_k = \sum_{k=1}^L c_{L+1-k}
\label{92}
\end{eqnarray}
for arbitrary summands $c_k$.
We thus may replace all indices $k$ in Eq.~(\ref{87})
by $L+1-k$, and similarly for $l$.
According to Eq.~(\ref{24}), this means that 
$U_{k\nu}$ is replaced by $(-1)^{\nu+1} U_{k\nu}$
and analogously for all the other factors in Eq.~(\ref{89}).
Exploiting Eq.~(\ref{19}) and
denoting the right-hand  side of Eq.~(\ref{87}) as
a function $F(\beta,J,G)$ of the three basic model 
parameters $\beta$, $J$, and $G$,
one thus finds after some elementary calculations that
$F(\beta,J,G)=F(\beta,J,-G)$.
Similarly, one can verify that $F(\beta,-J,-G)=F(\beta,J,G)$
and $F(-\beta,J,G)=-F(\beta,J,G)$.
Altogether, we thus can conclude that Eq.~(\ref{87}) 
is an odd function of $\beta$, and an even function of 
$J$ and of $G$.
Likewise, one can show (see also Ref.~\cite{rei25})
that $\langle s_l^z \rangle_{\rm th}$ 
in Eqs.~(\ref{40}) and (\ref{41}) 
is an even function of $J$, 
and an odd function of $\beta $ and of $G$.
In the same vein, the specific value of $G$ which solves
Eq.~(\ref{64})  may be considered as a function of 
$\beta$, $J$, and $a$.
Similarly as before, by exploiting Eqs.~(\ref{19}), (\ref{39}), (\ref{64}),
and (\ref{92}), one then can conclude that this function $G(\beta, J, a)$
is an odd function of $\beta$ and an even function of $J$.
Observing that $f(-E)=1-f(E)$ one moreover can verify that
\begin{eqnarray}
G(\beta , J, L-a)=-G(\beta,J,a)
\ .
\label{93}
\end{eqnarray}
Combining these findings for $F(\beta,J,G)$ and $G(\beta,J,a)$
it follows that Eq.~(\ref{87}) remains unchanged when replacing $a$ by $L-a$,
while $\langle s_l^z \rangle_{\rm th}$ in Eqs.~(\ref{40}) and (\ref{41}) 
exhibits a sing-change.
In view of these symmetries it is usually sufficient to consider 
$a$-values with the property 
$a\leq L/2$.

%%%%%%%%%%%%%%%%%%%%%%%%%%%%%%%%%%%%%%%%%%%%%%%%%%%%%%%
\begin{figure}
\hspace*{-0.4cm}
\includegraphics[scale=1.0]{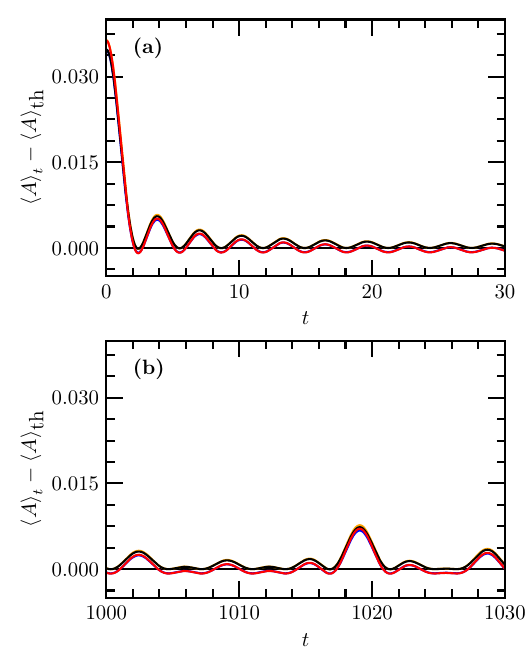}
\caption{
Red:
Numerically exact difference of the expectation values in 
Eqs.~(\ref{4}) and (\ref{7}) for the XX-model (\ref{1}) with $J=1$ and $L=48$,
employing the constrained initial state (\ref{10})
and the corresponding thermal equilibrium state (\ref{11})
with $a=L/4$ and $\beta=1$.
(a): initial relaxation.
(b): long-time behavior.
The observable $A$ and the perturbation in Eq.~(\ref{6})
have been chosen as $V=A=s_{L/2}^z$ and $g=0.2$.
As mentioned below Eq.~(\ref{11}), the choice of $G$ 
in Eq.~(\ref{1}) does not matter.
Black: 
Corresponding approximation from Eq.~(\ref{87}).
Blue:
Corresponding approximation from 
Eqs.~(\ref{15}), (\ref{16}), (\ref{42}),
and with $G$ in Eq.~(\ref{1}) chosen as detailed
% in and below Eq.~(\ref{64}), 
below Eq.~(\ref{87}), yielding $G=-1.219$.
For $t<2$ the blue line is almost completely covered by the 
black line, and for $t>2$ by the red line.
Orange:
Corresponding numerically exact results for the 
unconstrained setup, employing Eqs.~(\ref{5}), (\ref{8}),
and $G=-1.219$ (see above).
For $t<2$ the orange line is almost completely covered by the 
red line, and for $t>2$ by the black line.
}
\label{fig2}
\end{figure}
%%%%%%%%%%%%%%%%%%%%%%%%%%%%%%%%%%%%%%%%%%%%%%%%%%%%%%%

%%%%%%%%%%%%%%%%%%%%%%%%%%%%%%%%%%%%%%%%%%%%%%%%%%%%%%%
\section{Comparison with numerical results}
\label{s7}

The main objective of this section is to provide
a comparison of our analytical approximation (\ref{87}) 
%\PR{to illustrate the accuracy of the analytical approximation (\ref{87}) by comparison}
with numerically exact results.
A first example is provided by the black and red lines in
Fig.~\ref{fig2}, respectively.
Furthermore, the (hardly visible) blue line represents
the approximation (\ref{15}), which we utilized as
our starting point in the derivation of Eq.~(\ref{87}).
The differences between the blue and red lines
thus amount to a quantitative illustration
of the neglected corrections mentioned 
below Eq.~(\ref{16}).
We verified (not shown) that these differences indeed
become smaller upon decreasing $g$ as predicted
below Eq.~(\ref{16}).
Besides this approximation (\ref{15}),
in the derivation of Eq.~(\ref{87}) we furthermore neglected
corrections of order $1/L$, see below Eq.~(\ref{89}).
The latter are therefore quantified by the difference between 
the two approximations (\ref{87}) and (\ref{15}),
i.e., between the black and blue lines.
Fig.~\ref{fig2} thus implies that the approximation (\ref{15})
is significantly better than (\ref{87}) for $t>2$, but not
for $t<2$.

According to the discussion around Eq.~(\ref{87}),
the unconstrained setup from Eqs.~(\ref{5}) and (\ref{8})
is closely related to its constrained counterpart from
Eqs.~(\ref{10}) and (\ref{11}) provided the value of 
$G$ in Eq.~(\ref{19}) is chosen such that condition
(\ref{64}) is fulfilled.
The corresponding numerically exact results are depicted
as (hardly visible) orange line in Fig.~\ref{fig2}.
The quite good agreement of the red and orange lines
suggests that there may indeed exists a kind of
equivalence of the constrained and unconstrained 
ensembles.
If so, this would to our knowledge amount to the first
extension of such an equivalence of ensembles
into the realm of time-dependent expectation 
values in non-equilibrium systems.
However, we will later show that such a hypothetical
equivalence is no longer true for more general 
observables $A$.

%%%%%%%%%%%%%%%%%%%%%%%%%%%%%%%%%%%%%%%%%%%%%%%%%%%%%%%
\begin{figure}
\hspace*{-0.4cm}
\includegraphics[scale=1.0]{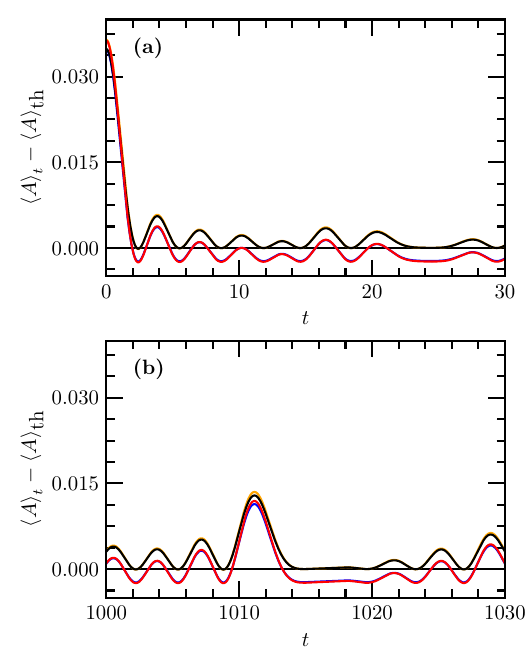}
\caption{
Same as in Fig.~\ref{fig2} but now for $L=16$
and $G = -1.214$.
}
\label{fig3}
\end{figure}
%%%%%%%%%%%%%%%%%%%%%%%%%%%%%%%%%%%%%%%%%%%%%%%%%%%%%%%

%%%%%%%%%%%%%%%%%%%%%%%%%%%%%%%%%%%%%%%%%%%%%%%%%%%%%%%
\begin{figure}
\hspace*{-0.4cm}
\includegraphics[scale=1.0]{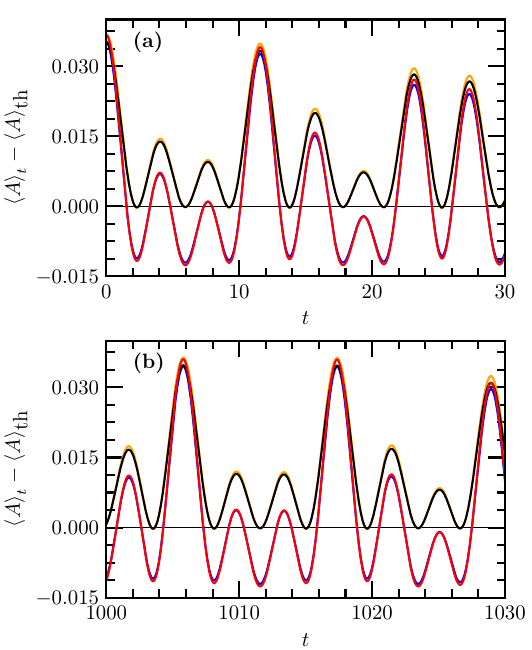}
\caption{
Same as in Fig.~\ref{fig2} but now for $L=4$
and $G = -1.1911$.
}
\label{fig4}
\end{figure}
%%%%%%%%%%%%%%%%%%%%%%%%%%%%%%%%%%%%%%%%%%%%%%%%%%%%%%%

Next we turn to the question of how all these results 
depend on the system size $L$.
In doing so, we remark that the value of $L=48$ in Fig.~\ref{fig2} 
is already close to the upper limit of what is numerically feasible
for us: The dimensionality of the system's Hilbert space is
$2^{48}\simeq 3\cdot 10^{14}$, and the dimensionality of the
pertinent eigenspace $\hr_a$ (see above  Eq.~(\ref{9}))
with $a=L/4=12$ is approximately $7\cdot 10^{10}$.
Therefore, instead of further increasing $L$, we
focus on how things change for smaller values of $L$,
namely $L=16$ in Fig.~\ref{fig3} and $L=4$ in Fig.~\ref{fig4},
corresponding to dimensionalities of the system's Hilbert spaces
of $2^{L=16}\simeq 7\cdot 10^{4}$ and $2^{L=4}=16$, respectively,
while the dimensionalities of the eigenspaces $\hr_{a=L/4}$ 
are now $1820$ and $4$, respectively.

The very good agreement of the red and blue lines in all three 
Figs.~\ref{fig2}-\ref{fig4} confirms and quantitatively illustrates
the analytical prediction that
the approximation from Eqs.~(\ref{15}), (\ref{16}), and (\ref{42})
indeed works very well for arbitrary times $t$ and system 
sizes $L$.
Likewise, comparing the red and black lines confirms the prediction that
the approximation from Eq.~(\ref{87}) becomes better and 
better as $L$ increases (again for arbitrary $t$).
More precisely speaking, the black lines are actually predicted
(and seen) to approach the blue rather than the red lines,
the differences essentially decreasing as $1/L$.

Furthermore, the behavior for large $t$ observed in Figs.~\ref{fig2}-\ref{fig4}
confirms and quantitatively illustrates the analytical prediction of 
thermalization according to Eqs.~(\ref{90}) and (\ref{91}).

%More precisely speaking,
In more detail,
the temporal oscillations (or fluctuations) in Figs.~\ref{fig2}-\ref{fig4}
are seen to decrease up to times $t$ on the order of  the 
system size $L$.
For even larger times $t$, the temporal ``fluctuations'' 
are observed to become again notably larger (but still approaching
zero for $L\to\infty$ in accordance with Eqs.~(\ref{90}) and (\ref{91})).
Such features are well-known from previous numerical 
and analytical investigations of similar systems and are 
therefore not further pursued here.

For various other choices of 
%perturbations $V$ and observables $A$ of the form   (\ref{84}) 
$\mu$ and $\nu$ in Eq.~ (\ref{84}) 
we found a similar agreement of the
numerics with the analytical predictions, and likewise for other choices of the 
model parameters $J$, $a$, $\beta$, $g$.
However, we recall that the main results of our present paper consist 
of well-controlled analytical approximations, while such a 
more systematic comparison with numerical findings goes 
beyond our present scope.

Finally, for other perturbations $V$ and observables $A$
than in Eq.~(\ref{84}) a few further examples will be 
presented in Sec. \ref{s9}.

%%%%%%%%%%%%%%%%%%%%%%%%%%%%%%%%%%%%%%%%%%%%%%%%%%%%%%%
\section{Results for fixed $a$ and large $L$}
%\section{The case $a=1$}
\label{s8}

Until now we focused on the case that the value of $a$ grows 
(approximately) linearly with the system size $L$, 
see in and around Eq.~(\ref{66}).
Let us now address the complementary case in which $a$ 
is arbitrary but fixed while $L$ tends to infinity.
Exploiting Eqs.~(\ref{19}) and (\ref{39}), one can infer
that the value of $G$
%, such that Eq.~(\ref{64}) is fulfilled,
which fulfills condition (\ref{64})
must diverge for asymptotically large $L$ in such a 
way that $\beta E_k\to \infty$ and thus $f(E_k)\to 0$ 
for all $k$.
In other words, the product $-\beta G$ must become very large.
Considering $a$ as arbitrary but fixed and $L$ as 
sufficiently large, we may thus approximate
$f(E_k)$ by $e^{-\beta E_k}$ according to 
Eqs.~(\ref{19}) and (\ref{39}).
Together with Eq.~(\ref{64}) 
%we thus arrive 
this yields, after a few steps, the approximation
\begin{eqnarray}
e^{-\beta G}=\frac{L\eta}{a}
\ ,
\label{94}
\end{eqnarray}
where we introduced
\begin{eqnarray}
\eta:=
\frac{1}{L}\sum_{k=1}^L e^{\beta J\cos(\frac{\pi k}{L+1})}
\ .
\label{95}
\end{eqnarray}
Similarly as before (see Eqs.~(\ref{69}), (\ref{76}), (\ref{79})), 
for large $L$ the approximation (\ref{94}) becomes asymptotically exact
and Eq.~(\ref{95}) converges towards
%this yields the asymtotically exact large $L$-approximation
\begin{eqnarray}
\eta=\int_0^1 dx  \ e^{\beta J\cos(\pi x)}
\ .
\label{96}
\end{eqnarray}
The anticipated divergence of $-\beta G$ is thus quantitatively
found to be logarithmic in $L$.
Upon closer inspection one moreover finds that
the relative error of the approximation (\ref{94})
decreases as $1/L$.

Next, exactly the same arguments and calculations as in 
Eqs.~(\ref{70})-(\ref{77}) can be repeated, except that 
$-\beta G$ in Eq.~(\ref{76}) now diverges with $L$ according to Eq.~(\ref{94}),
yielding together with Eq.~(\ref{95}) the large-$L$ asymptotics
\begin{eqnarray}
%\gamma = \frac{L\eta^2}{a}
\gamma = \frac{a}{L}
\ .
\label{97}
\end{eqnarray}
However, the line of reasoning below Eq.~(\ref{77})
is no longer valid. The technical reason is that the quantity
$\gamma L$ in Eq.~(\ref{77}) no longer 
%approaches zero 
tends to infinity
for large $L$ and hence the quantity of order $t^3$ in the exponent is no 
 longer negligible.
 This is particularly obvious for small values of $a$, but in principle
 is true for any given ($L$-independent) $a$.

In other words, our previously employed Darwin-Fowler method 
%can no longer be employed 
becomes useless when $a$ is kept fixed while $L\to\infty$.
In the following, we will show that, quite remarkably,
exactly the same approximation (\ref{87}), which we 
previously obtained by means of the Darwin-Fowler 
method, can still be obtained by means of a different 
line of reasoning.

%%%%%%%%%%%%%%%%%%%%%%%%%%%%%%%%%%%%%%%%%%%%%%%%%%%%%%%
%\vspace{0.8cm}
\subsection{The case $a=1$}
\label{s81}

As already mentioned below Eq.~(\ref{66}), the case $a=0$ is trivial.
In this section, we therefore consider
the next-smallest 
%non-trivial 
$a$-value, namely
$a=1$. We also recall 
that 
%also 
the case $a=L-1$ then readily follows by the 
symmetry properties in and below Eq.~(\ref{93}).

Thus focusing on $a=1$, our first remark is that the approximation (\ref{15})
remains valid provided the modified definition (\ref{42}) is employed 
in Eq.~(\ref{16}), see also Appendix~\ref{appA}.
A remarkable special feature of the case $a=1$ is that 
these Eqs.~{(\ref{15}), (\ref{16}), (\ref{42})
%three thermal expectation values on the right-hand side of Eq.~(\ref{42}) 
can in fact be evaluated in closed analytical form
without any further approximation, as we will now show.

From Eqs.~(\ref{9}) and (\ref{43}), one can conclude that the eigenspace
$\hr_{a=1}$ (see also above Eq.~(\ref{9})) is spanned by the eigenvectors 
$|\vec b\rangle$ in Eqs.~(\ref{18}) with the property
$\sum_{k=1}^Lb_k=1$. Thus, one of the components $b_k$ must be unity
and all the others zero, meaning that $|\vec b\rangle$ in Eqs.~(\ref{18})
must be of the form
\begin{eqnarray}
|k\rangle:=f^\dagger_k|0\rangle
\label{98}
\end{eqnarray}
with $k=1,...,L$.
As a consequence, the projector $P_{a=1}$ in Eq.~(\ref{45}) assumes the form
\begin{eqnarray}
P_1 = \sum_{k=1}^L |k\rangle\langle k|
\ .
\label{99}
\end{eqnarray}
Moreover, by exploiting Eqs.~(\ref{11}) and (\ref{17}) 
the thermal expectation value (\ref{7}) can be rewritten as
\begin{eqnarray}
\langle A\rangle_{\rm th} 
& = &
\sum_{k=1}^L w_k \, \langle k | A | k \rangle
\ ,
\label{100}
\\
w_k 
& := &
\frac{e^{-\beta E_k}}{\sum_{j=1}^L e^{-\beta E_j}}
\ , 
\label{101}
\end{eqnarray}
where $E_k$ is defined in Eq.~(\ref{19}).
Focusing again on the specific observable $A=s_\mu^z$ from Eq.~(\ref{84}), 
and exploiting Eqs.~(\ref{22}), (\ref{23}), one thus obtains
\begin{eqnarray}
\langle s_\mu^z\rangle_{\rm th} 
& = & B_\mu -1/2
\ ,
\label{102}
\\
B_\mu
& := &
\sum_{k=1}^L w_k \, |U_{k\mu}|^2
\ ,
\label{103}
\end{eqnarray}
where $U_{kl}$ is defined in Eq.~(\ref{24}).
Inferring from Eqs.~(\ref{101}) and (\ref{24}) that $\sum_{k=1}^Lw_k=1$ and $|U_{kl}|^2\leq 2/L$,
it follows that
\begin{eqnarray}
0\leq B_\mu \leq 2/L
\ ,
\label{104}
\end{eqnarray}
meaning that $\langle s_\mu^z\rangle_{\rm th}$ 
in Eq.~(\ref{102}) asymptotically
approaches the value $-1/2$ from above for large $L$.

By means of a similar but somewhat longer calculation
one can also evaluate the first term on the right-hand side 
of Eq.~(\ref{42}) for perturbations $V$ and observables $A$ 
of the form (\ref{84}),
yielding
\begin{eqnarray}
C_{\! V\!\!A}(t)
& = &
\sum_{k,l=1}^L w_k\, e^{i( E_l- E_k )t} \, U_{kl}^{\nu\mu} - B_\nu B_\mu
\ ,
\label{105}
\end{eqnarray}
where $U_{kl}^{\nu\mu}$ is defined in Eq.~(\ref{89}).
Introducing this result into Eqs.~(\ref{15}) and (\ref{16}),
one finally arrives at
\begin{eqnarray}
\langle s_\mu^z \rangle_t - \langle s_\mu^z\rangle _{\rm th}
& = & 
g \beta \!\left(
\sum_{k,l=1}^L h_{kl}(t) \, U_{kl}^{\nu\mu}  - B_\nu B_\mu
\!
\right)
,
\ \ \ \ \ \ 
\label{106}
\\
 h_{kl} (t)
& := & 
w_k \,\frac{e^{\beta(E_k-E_l)}-1}{\beta(E_k- E_l)}  \, e^{i( E_l- E_k )t} 
\ .
\label{107}
\end{eqnarray}
We emphasize once again that this result for $a=1$
has been derived from Eq.~(\ref{15}) (together with Eqs.~(\ref{16}) and (\ref{42}))
without any further approximation or restriction regarding the
system size $L$ and the time $t$.
Moreover, one can explicitly verify by means of Eqs.~(\ref{19})
the general prediction below Eq.~(\ref{42}) that this approximation 
is independent of the choice of $G$.

One readily sees that the second factor on the right-hand side of Eq. (\ref{107})
is positive and can be upper bounded with the help of Eq.~(\ref{19}) by
\begin{eqnarray}
\vartheta := \frac{e^{2|\beta J|}-1}{2|\beta J|}
\ .
\label{108}
\end{eqnarray}
Similarly as in Eq.~(\ref{104}) one thus can conclude that
\begin{eqnarray}
\left| \langle s_\mu^z \rangle_t - \langle s_\mu^z\rangle _{\rm th} \right|
& \leq & 
4 \, | g \beta | \left(\frac{\vartheta}{L}+\frac{1}{L^2}\right)
\ .
\label{109}
\end{eqnarray}
Note that this result applies to arbitrary times $t$.
Hence, the issue of thermalization, 
which strictly speaking only makes sense in the thermodynamic limit
$L\to\infty$ (see also around Eqs.~(\ref{90}), (\ref{91}) and at the 
end of Sec. \ref{s7}), is essentially trivial in our present case $a=1$.

%%%%%%%%%%%%%%%%%%%%%%%%%%%%%%%%%%%%%%%%%%%%%%%%%%%%%%%
\begin{figure}
\hspace*{-0.4cm}
\includegraphics[scale=1.0]{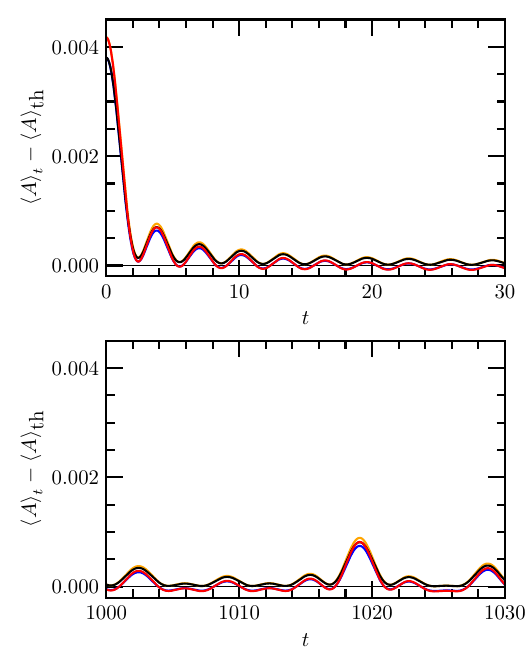}
\caption{
Same as in Fig.~\ref{fig2} but now for $a=1$
and $G = -4.0728$.
Note that the scaling of the $y$-axis is also different.
}
\label{fig5}
\end{figure}
%%%%%%%%%%%%%%%%%%%%%%%%%%%%%%%%%%%%%%%%%%%%%%%%%%%%%%%

Nevertheless, it is of interest to see how well the 
approximation  (\ref{106}) 
(which in turn is equivalent to (\ref{15})) 
works in our present case $a=1$ for finite, 
and possibly even quite small 
system sizes $L$.
A first such comparison with numerically exact
results is provided in Fig.~\ref{fig5}
for $L=48$.
Similarly as in the caption of Fig.~\ref{fig2},
the blue line in Fig.~\ref{fig5} represents the
above approximation (\ref{106})
(or (\ref{15})), and is hardly distinguishable
from the red line (exact result) for all $t>2$,
while for $t<2$ it is nearly covered by the black 
line.
A second example with $a=1$
is depicted in Fig.~\ref{fig4},
but now for $L=4$. 
The overall conclusion is that our present 
approximation for $a=1$ works practically 
equally well as in the case $a=L/4$, which we
discussed in detail in Sec.~\ref{s7}.

Next we turn to the promised derivation of the same 
approximation as in Eq.~(\ref{87}), but now for $a=1$
and without employing the Darwin-Fowler method.
Namely, by recalling the considerations above
Eq.~(\ref{98}) we can rewrite $Z$ from 
Eq.~(\ref{48}) as
\begin{eqnarray}
Z=\sum_{k=1}^L e^{-\beta E_k}
\ ,
\label{110}
\end{eqnarray}
implying
\begin{eqnarray}
\frac{\partial}{\partial E_k}  \ln Z =\frac{-\beta e^{-\beta E_k}}{\sum_{j=1}^L e^{-\beta E_j}}
\ .
\label{111}
\end{eqnarray}
Note that these equations are still exact and independent of $G$.
In a next step we fix the value of $G$ via the same 
relation (\ref{64}) as before (but now with $a=1$).
Together with Eq.~(\ref{94}) and the discussion 
above  Eq.~(\ref{94}) it follows that 
$e^{-\beta E_k}$ can be approximated by $f(E_k)$
up to a relative error of the order of $1/L$.
Accordingly, we can infer from Eq.~(\ref{111}) the approximation
\begin{eqnarray}
\frac{\partial}{\partial E_k}  \ln Z=\frac{-\beta f(E_k)}{\sum_{j=1}^L f(E_j)}
\label{112}
\end{eqnarray}
up to a relative error of order $1/L$.
Exploiting Eq.~(\ref{64}) once more we thus recover
Eq.~(\ref{38}) up to a relative error of order $1/L$.
In other words, we find ourselves in the same situation 
as discussed below Eq.~(\ref{83}).
Likewise one finds that also the considerations 
%above Eq.~(\ref{84})
around Eqs.~(\ref{84})-(\ref{86})
remain valid in our present case $a=1$, thus yielding
again the same approximation as in (\ref{87})
up to a relative error of order $1/L$.

As usual, this approximation (\ref{87}) is depicted as black
line in Figs.~\ref{3} and \ref{4} for $L=4$ and $L=48$,
respectively.
The main conclusion is that while the absolute values
decrease with $L$ as predicted in Eq.~(\ref{109}), the relative 
error still decreases in a very similar way as for $a=L/4$
in Figs.~\ref{fig2}-\ref{fig4}, i.e., the absolute error of
the approximation (\ref{87}) now decreases as $1/L^2$.

%%%%%%%%%%%%%%%%%%%%%%%%%%%%%%%%%%%%%%%%%%%%%%%%%%%%%%%
\subsection{More general $a$}
\label{s82}

Our first main result for $a=1$ was the closed analytical 
evaluation of Eq.~(\ref{15}), resulting in (\ref{106}).
For $a=2$, a generalization of this result
is in principle still feasible, but the calculations become very 
tedious and the final formula is not very illuminating.
For a general but fixed value of $a$, such a generalization
seems to become even in principle unfeasible.

On the other hand, our stronger approximation
in and around Eqs.~(\ref{110})-(\ref{112}), 
resulting in Eq.~(\ref{87}) and entailing an additional
relative error of order $1/L$, 
can be readily generalized to arbitrary 
values of $a$.
We first exemplify the details for $a=2$.
Similarly as above Eq.~(\ref{98}), the eigenspace
$\hr_{a=2}$ is now spanned by the eigenvectors 
$|\vec b\rangle$ with the property
$\sum_{k=1}^Lb_k=2$, i.e., two of the components $b_k$ 
must be unity and all the others zero.
Denoting by $k_1$ the smaller among the two indices $k$
with $b_k=1$, and by $k_2$ the larger one,
the generalization of Eq.~(\ref{110}) to the case $a=2$
is then found to assume the form
\begin{eqnarray}
Z=\sum_{k_1<k_2} e^{-\beta (E_{k_1}+E_{k_2})}
\ ,
\label{113}
\end{eqnarray}
where $\sum_{k_1<k_2}$ indicates a sum over all
$k_1,k_2\in\{1,...,L\}$ with the property $k_1<k_2$.
One thus can infer that
\begin{eqnarray}
Z & = & \frac{1}{2}\left(\sum_{k_1,k_2=1}^L e^{-\beta (E_{k_1}+E_{k_2})} - \sum_{k=1}^L e^{-2\beta E_k}\right)
\nonumber 
\\
& = &  \frac{1}{2}\left(\sum_{k=1}^L e^{-\beta E_k}\right)^2 -  \frac{1}{2} \sum_{k=1}^L e^{-2\beta E_k}
\ .
\label{114}
\end{eqnarray}
Choosing $G$ as below Eq.~(\ref{111}), it follows again that $e^{-\beta E_k}$
can be approximated by $f(E_k)$ and hence the first term on the right-hand
side of Eq.~(\ref{114}) by $(1/2)a^2=2$.
Exploiting Eq.~(\ref{94}) one moreover sees that the second term on the
right-hand side of Eq.~(\ref{114}) is of order $1/L$ and thus negligible 
within our present approximation.
Similarly as in Eqs.~(\ref{111}) and (\ref{112}) we thus obtain
up to a relative error of the order $1/L$ the approximations 
\begin{eqnarray}
\frac{\partial}{\partial E_k}  \ln Z 
=
 \frac{-2\beta e^{-\beta E_k}}{\sum_{j=1}^L e^{-\beta E_j}}
=
\frac{ -2\beta f( E_k)}{\sum_{j=1}^L f(E_j)}
\ .
\label{115}
\end{eqnarray}
Finally, the same arguments as below Eq.~(\ref{112}) 
then yield again the approximation (\ref{87}).
%up to a relative error of order $1/L$.

The extension of the above line of reasoning for $a=2$
to arbitrary values of $a$ is straightforward.
Altogether, we thus recover the same approximation 
as in Eq.~(\ref{87}) for any given ($L$-independent)
value of $a$ and up to a relative error of the order 
$1/L$.
Moreover, focusing on large $L$, the quantities $f_{kl}$ in 
Eq.~(\ref{88}) can be approximated as follows.
Recalling that $G$ must be chosen such that Eq.~(\ref{64})
is fulfilled (see below Eq.~(\ref{87})), the same considerations
as above Eq.~(\ref{94}) are still valid.
One thus can infer that
\begin{eqnarray}
\tanh(\beta E_k/2)=1-2e^{-\beta E_k} + \ord (e^{-2\beta E_k})
\ .
\label{116}
\end{eqnarray}
Employing the modified ($G$-independent) energies
\begin{eqnarray}
\tilde E_k:=E_k+G=-J\cos(\pi k/(L+1))
\ ,
\label{117}
\end{eqnarray}
see also Eq.~(\ref{19}), and utilizing the approximation (\ref{94})
it follows that
\begin{eqnarray}
\tanh(\beta E_k/2)=1-\frac{2a}{L\eta}
e^{-\beta \tilde E_k} + \ord (L^{-2})
\ .
\label{118}
\end{eqnarray}
Hence, Eq.~(\ref{88}) implies the approximation
\begin{eqnarray}
f_{kl} = \frac{a}{L\eta} 
\frac{e^{-\beta\tilde E_l}-e^{-\beta\tilde E_k}}{\beta(\tilde E_k-\tilde E_l)}
\label{119}
\end{eqnarray}
up to a relative error of the order $1/L$.
Introducing this approximation into Eq.~(\ref{87}), one readily 
recovers similar results as in and below Eq.~(\ref{109}), 
but now for arbitrary values of $a$.
By means of analogous (but simpler) calculations
also the results in Eqs.~(\ref{102}) and (\ref{104})
can be generalized to arbitrary values 
of $a$.

Finally, we recall once more that similar results in 
cases with a fixed ($L$-independent) value of $L-a$ 
can be readily inferred from the above findings 
for fixed $a$ by means of the symmetry properties 
in and below Eq.~(\ref{93}).

%%%%%%%%%%%%%%%%%%%%%%%%%%%%%%%%%%%%%%%%%%%%%%%%%%%%%%%
\section{More general observables and perturbations}
\label{s9}

Until now, we focused on perturbations $V$ and observables $A$ of the
specific form (\ref{84}), resulting in the analytical approximation (\ref{87})
and the concomitant prediction of thermalization below Eq.~(\ref{91}).
In this section we address more general perturbations $V$ and observables $A$.

%%%%%%%%%%%%%%%%%%%%%%%%%%%%%%%%%%%%%%%%%%%%%%%%%%%%%%%
\subsection{\LD{Detailed discussion}}
\label{s91}

To begin with, let us consider any vector 
$|\vec b\rangle$ in Eq.~(\ref{18})
with the property $\sum_{k=1}^L b_k = a$.
%,meaning that $|\vec b\rangle$ is contained in the eigenspace 
%$\hr_a$, see also Eqs. (\ref{45}), (\ref{46}) and 
%above Eq.~(\ref{9}).
Next, we define the auxiliary vector
\begin{eqnarray}
|\vec b'\rangle :={\bf f} |\vec b\rangle
\ ,
\label{120}
\end{eqnarray}
where ${\bf f}$ is some product of creation and 
annihilation operators.
The simplest example is ${\bf f}=f^\dagger_j$
with $j\in\{1,...,L\}$.
Employing Eq.~(\ref{18}) and the anticommutation relation
$f_j^\dagger f_k^\dagger=-f_k^\dagger f_j^\dagger$
one can infer that $|\vec b'\rangle =0$ (zero vector) if $b_j=1$
and that 
%$\sum_{k=1}^L b_k' = a + (-1)^n$ 
$\sum_{k=1}^L b_k' = a + 1$
otherwise.
%where $n:=\sum_{k=1}^j b_k$.
In either case it follows with Eqs.~(\ref{45}) and (\ref{20})
that $P_a|\vec b'\rangle=0$, and with Eq.~(\ref{120}) that
\begin{eqnarray}
P_a {\bf f} |\vec b\rangle = 0 \ 
%\mbox{for any  $|\vec b\rangle\in\hr_a$.}
\mbox{for any  $|\vec b\rangle$ with $\sum_{k=1}^Lb_k=a$.}
\label{121}
\end{eqnarray}
The same conclusion (\ref{121})
is obtained when choosing ${\bf f}=f_j$,
and more generally, whenever ${\bf f}$ is a product consisting of
an {\em odd} number of creation and annihilation operators 
(since each of them either generates the zero vector or 
contributes a summand $\pm 1$ to the difference 
$a-\sum_{k=1}^L b'_k$).

Next we consider any initial state $\rho(0)$ with the property
\begin{eqnarray}
P_a \rho(0) P_a=\rho(0)
\ .
\label{122}
\end{eqnarray}
Particular examples are provided by Eqs.~(\ref{10}) 
and (\ref{11}).
According to Eq.~(\ref{45}) and 
the discussion above Eq.~(\ref{9}) 
this means that $\rho(0)$ only acts nontrivially (has only support)
within the eigenspace $\hr_a$.
Recalling that $P_a$ commutes with $H$, 
and exploiting Eqs.~(\ref{3}) and (\ref{122}), 
we thus can rewrite Eq.~(\ref{4}) in the form
\begin{eqnarray}
\langle A\rangle_t=\tr\{\rho(t) P_a A\}
\ .
\label{123}
\end{eqnarray}
Utilizing the basis $|b\rangle$ from Eq.~(\ref{18})
to evaluate the trace, and 
observing Eq.~(\ref{121}) it follows that
\begin{eqnarray}
\langle A\rangle_t = 0
\label{124}
\end{eqnarray}
whenever $A$ is a product consisting of
an odd number of creation and annihilation 
operators, or any linear combination of such 
products.
Important examples are all single-spin operators 
$s_l^x$ and $s_l^y$,
as can be inferred from Eqs.~(\ref{25}), (\ref{26}), and (\ref{23}).
Further examples of operators $A$ admitted in Eq.~(\ref{124}) are
%Moreover, one readily sees that any product 
arbitrary products of spin operators of the form
$s_l^{\tau}$,
where $l\in\{1,...,L\}$ and $\tau\in\{x,y,z\}$ may or may not be different for each factor,
%is admitted in Eq.~(\ref{124}), 
provided the total number of factors 
%of the form $s_l^x$ and $s_l^y$ 
with $\tau\in\{x,y\}$
is odd,
as well as any linear combination of such products.
Likewise, one finds for the thermal equilibrium value
in Eq.~(\ref{7}) of any such observable $A$ that
\begin{eqnarray}
\langle A\rangle_{\rm th} = 0 
\label{125}
\end{eqnarray}
when employing the ``constrained'' equilibrium 
ensemble from Eq.~(\ref{11}).
In other words, all those observables $A$ always 
exhibit thermalization in the rather trivial sense that
\begin{eqnarray}
\langle A\rangle_t = \langle A\rangle_{\rm th}
\label{126}
\end{eqnarray}
is exactly fulfilled for all times $t$.
In the same vein, one furthermore 
can show that
\begin{eqnarray}
\langle V P_a A(t)\rangle_{\rm th} = 0 
\ .
\label{127}
\end{eqnarray}
Observing Eqs.~(\ref{124}), (\ref{42}), and (\ref{16})
we thus obtain
\begin{eqnarray}
\tilde C_{\! V\!\!A}(t) = 0 
\ .
\label{128}
\end{eqnarray}
As a consequence, our approximation
(\ref{15}) is found to perfectly reproduce the 
exact result (\ref{126}).
In particular, any initial state satisfying Eq.~(\ref{122})
is admitted, including those from Eq.~(\ref{10}) with
arbitrary perturbations $V$ in Eq.~(\ref{6}),
and it is not necessary that the conditions 
discussed below Eq.~(\ref{16}) are fulfilled.

Particularly simple examples exhibiting the properties
(\ref{124}) and (\ref{125}) are observables $A$ of the
form $s_l^{x,y}$ and constrained initial conditions 
(\ref{10}) with perturbations of the form 
$V=A$ in Eq.~(\ref{6}).
Exactly the same examples, but with unconstrained 
initial conditions (\ref{5}), have been analytically and 
numerically explored in Ref.~\cite{rei25} 
(see Section V therein), finding quite 
non-trivial behavior of the difference 
$\langle A\rangle_t - \langle A\rangle_{\rm th}$.
In other words, and in contrast to the findings
around Eq.~(\ref{84}), the constrained case is
{\em not} equivalent to any unconstrained
counterpart.

In passing we note that for any of the observables 
$A$ as specified below Eq.~(\ref{124}), we can infer 
from Eq.~(\ref{121}) that
$\langle \vec b|A|\vec b\rangle = 0$ for all energy 
eigenstates $|\vec b\rangle$ (see in and around Eq.~(\ref{18})).
Moreover, the concomitant energy eigenvalues (\ref{17})
can be shown to exhibit a large number of degeneracies,
see for instance Appendix A.5 in Ref.~\cite{rei25} for 
a detailed proof.
This means that besides $|\vec b\rangle$ 
there exists a large variety of other energy eigenbases.
Denoting by $|n\rangle$ any such basis, which is simultaneously
also an eigenbasis of the conserved quantity $S_z$, 
one can again conclude from Eq.~(\ref{124}) that 
$\langle n|A|n\rangle=0$ for all $n$.
In other words, any of those observables $A$ 
is found to satisfy the so-called eigenstate
thermalization hypothesis (ETH) \cite{dal16} rigorously
(and in a quite trivial sense) 
for any energy eigenbasis which simultaneously 
diagonalizes the conserved quantity $S_z$.
The latter property is in fact sometimes implicitly taken 
for granted already in the very definition of the ETH.

%%%%%%%%%%%%%%%%%%%%%%%%%%%%%%%%%%%%%%%%%%%%%%%%%%%%%%%
\subsection{\LD{Synopsis and Perspectives}}
\label{s92}

\LD{Here, we summarize our most important findings regarding the
occurrence of thermalization for the XX-model (\ref{1}) 
with initial condition (\ref{10}).}
%may be summarized as follows.}

\LD{In the main part of the paper we focused on local
perturbations and observables of the specific form (\ref{84}), 
analytically predicting
thermalization at least for sufficiently small values of 
$g\beta$ and small-to-moderate values of $\beta$,
as specified more precisely below Eq.~(\ref{16}).}

\LD{In the previous subsection, we moreover predicted
thermalization
whenever the observable $A$ can be written as a 
product of spin operators of the form $s_l^{\tau}$,
%where $l\in\{1,...,L\}$ and $\tau\in\{x,y,z\}$,
%and 
where $l$ and $\tau$ may or may not be 
different for each factor, 
provided the total number of factors 
with $\tau\in\{x,y\}$ is odd.
The same prediction immediately carries over to
arbitrary linear combination of such observables.
In all this, arbitrary perturbations $V$ are
admitted in (\ref{6}),
and the predicted thermalization actually 
assumes the rather trivial form (\ref{124}), (\ref{125}).}

%Focusing on  
%for observables $A$ beyond those already covered below Eq.~(\ref{124}),
%those 
\LD{Concerning
observables $A$ which are {\em not} of 
%the type as specified below Eq.~(\ref{124}),
the above specified type,}
a much less trivial behavior than in 
Eqs.~(\ref{124}) and (\ref{125}) is generally expected, 
and analytical results are much harder to obtain.
Particular examples are cases in which our
approximation (\ref{15}) is still applicable
(see below Eq.~(\ref{16})).
Then, a generalization of Secs.~\ref{s3}-\ref{s5} is
expected to be in principle straightforward.
In practice, the explicit calculations
become technically quite involved for single-spin 
operators of the form (\ref{25}) with $l>1$, 
and likewise for products of more than one spin 
of the form $s_l^{x,y,z}$,
%and are therefore not further pursued here.
hence we do not further pursue here such cases.

Intuitively, it seems reasonable to conjecture
that thermalization will still occur in such cases
at least for a large variety of {\em local} perturbations 
$V$ in Eq.~(\ref{6}).
On the other hand, it is analytically
and numerically well-established that integrable 
systems such as in Eq.~ (\ref{1}) generally do not
thermalize after a {\em global} 
quench \cite{bar70,bar71,gog16,dal16,mor18}.

\LD{Finally, when the perturbation $V$
is a  product of spin operators of the form $s_l^{\tau}$
with a odd number of factors  with $\tau\in\{x,y\}$,
we again predicted in the previous subsection
the occurrence of  thermalization,
now assuming the rather trivial form
(\ref{126}).
More precisely speaking, this prediction applies 
at least to all normalized observables $A$, 
sufficiently small values of $g\beta$, 
and small-to-moderate values of $\beta$,
as detailed below Eq.~(\ref{16}).}

\LD{Similarly as for the observables $A$, 
an extension to even more general perturbations 
$V$ goes beyond the scope of our present work.}

%%%%%%%%%%%%%%%%%%%%%%%%%%%%%%%%%%%%%%%%%%%%%%%%%%%%%%%
\section{Summary and Conclusions}
\label{s10}

Analytically demonstrating that some given model system
and initial state exhibit the property of thermalization 
without employing any unproven assumption or hypothesis 
is known to be a notoriously difficult task, and
has been accomplished until now only for a few 
quite special examples (see also Sec.~\ref{s1}).
One of them has been elaborated in Ref.~\cite{rei25}, 
where the initial state
is given by a canonical Gibbs ensemble of a weakly and 
locally perturbed XX-spin chain, while the actual 
system of interest consist in the unperturbed XX-model.
Here we extended this setup to more
general initial states, namely the restrictions or projections
of a canonical Gibbs ensemble to some present eigenspace 
of the total spin in $z$-direction (conserved quantity 
of the XX-model).
Such constrained ensembles arise quite naturally
after performing a measurement of the total spin in the corresponding
unconstrained ensemble (see Sec.~\ref{s2}).

From a more general perspective, any
such additional constraint increases the number 
of different possible initial conditions,
and pushes 
%the considered 
those initial conditions further into the direction
of pure states. Moreover, the linearity 
of quantum mechanics admits immediate 
generalizations to arbitrary linear 
combinations of such initial conditions.
In other words, larger and larger classes of initial
conditions are covered by imposing more and more 
constraints.

A first key point of our approach is an extension of the
Darwin-Fowler method, which is well-established
in thermal equilibrium, into the non-equilibrium 
realm.
As a byproduct of this method, one furthermore
recovers the equivalence of ensembles, which is again
well-established in the case of equilibrium 
systems, and which is extended here for the first time
to non-equilibrium systems.
However, the Darwin-Fowler method is actually
not applicable to all pertinent observables,
hence we worked out a different approach to
deal with some of them in 
%Sec.~\ref{s9}.
\LD{Secs.~\ref{s8} and \ref{s9}}
While the so obtained results turned out to be
rather trivial with respect to the issue of thermalization
itself,
they enabled us to conclude that the above-mentioned 
equivalence of ensembles breaks down 
for these observables.
In turn, this also means that the equivalence of
ensembles cannot be trivial or immediately 
obvious in those above mentioned cases 
where it does apply.

%\vspace{0.2cm}
%%%%%%%%%%%%%%%%%%%%%%%%%%%%%%%%%%%%%%%%%%%%%
\begin{center}--------------------------------------------\end{center}
This work was supported by the 
Deutsche Forschungsgemeinschaft (DFG, German Research Foundation)
%under Grant No. 355031190 within the Research Unit FOR 2692,
under Grants No.
502254252,
%(Projekt Angelike)
575546997,
%(Projekt Stegelmann)
and 
by the Paderborn Center for Parallel 
Computing (PC$^2$) within the project 
HPC-PRF-UBI2.
%%%%%%%%%%%%%%%%%%%%%%%%%%%%%%%%%%%%%%%%%%%%%

%%%%%%%%%%%%%%%%%%%%%%%%%%%%%%%%%%%%%%%%%%%%%
%%%%%%%%%%%%%%%%%%%%%%%%%%%%%%%%%%%%%%%%%%%%%
%\vspace*{0.5cm}
\appendix
%%%%%%%%%%%%%%%%%%%%%%%%%%%%%%%%%%%%%%%%%%%%%%%%%%%%
\section{Derivation of the results in and around Eq. (\ref{42})}
\label{appA}

We always tacitly employ the definitions (\ref{10}) and (\ref{11})
for instance in Eqs.~(\ref{3}), (\ref{4}), (\ref{7}), or (\ref{12}).
As already stated below Eqs. (\ref{9}) and (\ref{11}), 
$P_a$ is a projector onto some eigenspace $\hr_a$ of $S_z$,
commuting with $H$ but not necessarily with 
$H_{\! g}$ from (\ref{6}) and thus with $V$.
Accordingly, one of the two factors $P_a$ 
is redundant in both definitions
in (\ref{11}) and in the trace in (\ref{10}), but generally not in the
first factor on the right-hand side of Eq.~(\ref{10}).

Next we define for any given observable $A$ its 
restriction (reduction) to the above-mentioned
sub-space $\hr_a$ as
\begin{eqnarray}
\tilde A:=P_aAP_a
\ ,
\label{a1}
\end{eqnarray}
and the corresponding time-dependent observables 
in the Heisenberg picture 
%(see also Eq.~(6) in \cite{rei24})
(see also Eq.~(\ref{13}))
as
\begin{eqnarray}
\tilde A(t) & := & e^{iHt}\tilde A\, \e^{-iHt}
\ .
\label{a2}
\end{eqnarray}
Again, one readily sees that multiplying the right-hand side 
of Eq.~(\ref{a2}) by $P_a$ 
from both sides has no effect, and that
subsequently replacing $\tilde A$ by $A$ has again no effect,
implying  (with Eq.~(\ref{13})) that
\begin{eqnarray}
\tilde A(t)=P_aA(t)P_a
\label{a3}
\end{eqnarray}
and with Eq.~(\ref{12}) that
\begin{eqnarray}
\langle A\rangle_t & = & \tr\{\rho(0) A(t)\} = \tr\{\rho(0) \tilde A(t)\} = \langle \tilde A\rangle_t 
\, .
\label{a4}
\end{eqnarray}
Likewise, one can infer from Eq.~(\ref{7}) that
\begin{eqnarray}
\langle A\rangle_{\!\rm th} =\tr\{\rho_{\rm can} A\} = \tr\{\rho_{can} \tilde A\}
\ .
\label{a5}
\end{eqnarray}
Finally, we employ an analogous slight modification of the definition (\ref{14}), 
namely
\begin{eqnarray}
C_{\! V\!\!A}(t):=
%\tr\{\rho\;\! V\! \tilde A(t)\} - V_{th} A_{th}
\langle V\! \tilde A(t) \rangle_{\!\rm th} - 
\langle V\rangle_{\!\rm th} \langle A\rangle_{\!\rm th}
\ .
\label{a6}
\end{eqnarray}
The most obvious difference of this definition
compared to the one in
Eq.~(\ref{14}) is the extra ``tilde'' on the right-hand side of Eq.~(\ref{a6}).
A less obvious difference both in Eqs.~(\ref{a5}) and (\ref{a6}) is that
the modified definition of $\rho_{\rm can}$ from 
Eq.~(\ref{11}) is implicitly utilized.
Again (as already repeatedly observed above),
the term $V\! \tilde A(t)$ on the right-hand side of Eq.~(\ref{a5})
could be equivalently replaced by $\tilde V\! A(t)$, or
by $\tilde V\! \tilde A(t)$, or  by $V P_a A(t)$, and so on,
but generally {\em not} by $V\! A(t)$.

Employing the above definitions, and
focusing on local operators $V$ and $A$, 
Eqs. (\ref{15}), (\ref{16}) and the discussion below
Eq. (\ref{16}) can be recovered step by step
{\em exactly} as in Sec. II and Appendix A of \cite{rei24},
%As a matter of fact, the derivation of this result can be 
%{\em exactly} taken over from Sec. II and Appendix A of \cite{rei24}, 
except that the modified definitions (\ref{10}), (\ref{11}), and (\ref{42}) 
have to be employed, and that $A$ has to be replaced everywhere 
by $\tilde A$.
[Moreover, in the discussion below Eq.~(\ref{16}) one has to exploit 
the quite obvious relation $\opnorm{\tilde A}\leq\opnorm{A}$.]
Therefore, a more detailed recapitulation of this 
derivation is omitted here.
%Moreover, one readily recovers the findings in Sec. VI and Appendix B
%of \cite{rei24} in the special case that the additional condition 
%$[V,P]=0$ is fulfilled.

In other words, the main non-trivial task has already been
accomplished by the above specified modifications 
of the original definitions. 
Once these modifications are given, the remaining steps are
straightforward. 
But to actually find those appropriate modifications 
appears to us in hindsight as being not at all obvious.

A simple but important final observation is that 
we can replace $H$ everywhere by $P_a H$ without 
leading to any changes in all our above 
calculations.
Essentially, the reason is that everything ``takes place''
in the eigenspace $\hr_a$ corresponding to the 
projector $P_a$, see in and around 
Eqs.~(\ref{10}), (\ref{11}), and (\ref{a1}).
%Thus working with $P_H$ instead of $H$,
%the last term on the right-hand side 
Let us next rewrite $H$ in Eq.~(\ref{1}) as $H_0-GS_z$,
where $H_0$ is given by the first sum on the right-hand
side of Eq.~(\ref{1}), and where $S_z$ is defined in Eq.~(\ref{2}).
Together with Eq.~(\ref{9}) it follows that
$P_a H=P_aH_0 - G(a-L/2)$.
Since the last term, $G(a-L/2)$, is a constant, 
and since such a constant must be physically 
irrelevant, it follows that the actual value of $G$
cannot play any role.
In other words, we verified our claim appearing 
in the main text below Eq.~(\ref{42}).
%In fact, a quite similar reasoning can also be
%found above Eq. (\ref{66}).
%\PR{All this is moreover in accordance with and closely 
%related to the discussion below Eq.~(\ref{11}).}
%Moreover, these findings are also closely related 
%to the discussion below Eq.~(\ref{11}).

%%%%%%%%%%%%%%%%%%%%%%%%%%%%%%%%%%%%%%%%%%%%%%%%%%%%

%%%%%%%%%%%%%%%%%%%%%%%%%%%%%%%%%%%%%%%%%%%%%%%%%%%%


\begin{thebibliography}{99}
\bibitem{f3}
Given $|\vec b\rangle$ are the eigenvectors of a Hermitian
operator (see above Eq.~(\ref{17})), the orthonormality
property (\ref{20}) is only non-trivial in case of degeneracies.
\bibitem{f1}
More traditionally, the same result as in
Eq.~(\ref{58}) could also be obtained by means
of the residue theorem and employing a closed 
circular path of radius $r$ in the complex plane.
However, an elementary integration is 
actually sufficient to verify Eq.~(\ref{58}).
\bibitem{f2}
Strictly speaking one should take the derivative
with respect to $E_k$
before carrying out the saddle point approximation 
below Eq.~(\ref{77}). However, it is reasonable to expect
and can also be rigorously shown that the final result 
remains the same for large $L$.
\end{thebibliography}
\end{document}